\documentclass[a4paper,11pt]{article}
\usepackage[margin=25mm]{geometry}
\usepackage{amsmath,amssymb,amsthm,mathtools}
\usepackage{tikz}
\usepackage[unicode,pdfencoding=auto,hidelinks]{hyperref}
\usepackage{bookmark}
\hypersetup{
  pdftitle={A Constant-Competitive Algorithm for Online Metric Matching on the Line with o(log n) Amortized Recourse},
  pdfauthor={Tsubasa Harada},
  pdfsubject={Preprint}
}
\allowdisplaybreaks[2]
\numberwithin{equation}{section}

\theoremstyle{definition}
\newtheorem{theorem}{Theorem}[section]
\newtheorem{lemma}[theorem]{Lemma}
\newtheorem{proposition}[theorem]{Proposition}

\DeclareMathOperator{\OPT}{OPT}
\DeclareMathOperator{\dom}{dom}
\DeclareMathOperator{\rec}{rec}
\DeclareMathOperator{\Rec}{Rec}

\title{A Constant-Competitive Algorithm for Online Metric Matching on the Line with $o(\log n)$ Amortized Recourse}
\author{Tsubasa Harada\\
  Institute of Science Tokyo\\
  \texttt{harada.t.30af@m.isct.ac.jp}}
\date{}

\begin{document}
\maketitle

\begin{abstract}
Online metric matching (OMM) is the problem of assigning $n$ requests that arrive sequentially to $n$ servers given in advance, with the aim of minimizing the total assignment cost.
In OMM, assignments are irrevocable, and a constant competitive ratio cannot be achieved even on the line.
In contrast, in OMM with recourse, which allows previously arrived requests to be reassigned, a constant competitive ratio on the line is known to be achievable with $O(\log n)$ amortized recourse.

We give, for every $0<\varepsilon\le1$, a deterministic online algorithm for OMM with recourse on the line that is $(3+\varepsilon)$-competitive and has amortized recourse $O(\varepsilon^{-3}\sqrt{\log n})$.
This improves the dependence of the amortized recourse on $n$ from $O(\log n)$ to $O(\sqrt{\log n})$ while maintaining a constant competitive ratio.
\end{abstract}

\section{Introduction}
\label{sec:introduction}

Online metric matching (OMM) is the problem of assigning sequentially arriving requests to servers given in advance.
There are $n$ servers in a metric space, and $n$ requests arrive one by one.
Upon each arrival, an online algorithm must immediately assign the request to a server to which no other request is currently assigned.
Once an assignment is made, it cannot be changed later. The cost of an assignment is the distance between the request and the server, and the objective is to minimize the sum of these costs.

If the locations of all requests are known in advance, an optimal assignment can be obtained by computing a minimum-cost matching.
In the online setting, however, the algorithm must choose assignments without knowing the locations of future requests, so it cannot always obtain an optimal assignment.
We therefore evaluate an algorithm by its competitive ratio.
An algorithm is $\alpha$-competitive if, for every input, the cost of the matching it produces is at most $\alpha$ times the optimal cost.
For a randomized algorithm, this comparison uses the expected cost.

For OMM on general metrics, there is a deterministic $(2n-1)$-competitive algorithm, and this competitive ratio is optimal for deterministic algorithms~\cite{KalyanasundaramPruhs1993,KhullerMitchellVazirani1994}.
Randomized algorithms improve the competitive ratio to $O(\log^2 n)$, but an $\Omega(\log n)$ lower bound is known even for randomized algorithms~\cite{BansalBuchbinderGuptaNaor2014}.
When the metric space is restricted to the line, the deterministic Robust Matching (RM) algorithm~\cite{Raghvendra2016} has been shown to be $O(\log n)$-competitive~\cite{Raghvendra2018}.
However, an $\Omega(\sqrt{\log n})$ lower bound holds for every randomized algorithm, so a constant competitive ratio cannot be achieved even on the line~\cite{PesericoScquizzato2021}.

Motivated by these limitations, we consider OMM with recourse~\cite{GuptaKrishnaswamySandeep2020,MegowNoelke2025}, which allows previous assignments to be changed.
In this model, when a new request arrives, the algorithm can assign it and also change the assignments of previous requests.
The goal in OMM with recourse is to keep both the assignment cost and the number of reassignments small.

Allowing reassignments not only relaxes these theoretical limitations but also captures situations in which changes are possible but incur a burden.
For example, when selecting servers to which users connect for video streaming, it is possible to change a user's server, but one would like to balance the assignment cost against the number of temporary interruptions caused by switching servers.
In such situations, it is natural to control the assignment cost while limiting the number of reassignments, rather than prohibiting reassignments as in OMM~\cite{GuptaKrishnaswamySandeep2020}.

With no restriction on the number of reassignments, a competitive ratio of $1$ can be achieved by recomputing an optimal matching whenever a request arrives.
However, this may change the assignments of many requests.
Thus, when recourse is allowed, the key question is how many reassignments are needed to obtain a good competitive ratio~\cite{MegowNoelke2025}.
In this paper, we count as recourse the number of previous requests whose assignments change at each arrival, and evaluate this number in an amortized sense.
We say that the amortized recourse is at most $g(n)$ if, for every $t=1,\ldots,n$, the cumulative number of reassignments by the arrival of the first $t$ requests is at most $t\,g(n)$.
We also compare the assignment cost at each time with the optimal cost for the requests that have arrived by that time.

For OMM with recourse on the line, a deterministic $3$-competitive algorithm with $O(\log n)$ amortized recourse is known~\cite{GuptaKrishnaswamySandeep2020}.
Independently, an $O(1)$-competitive algorithm with $O(\log n)$ amortized recourse has also been given~\cite{MegowNoelke2025}.
More recently, for every fixed $\varepsilon>0$, a $(1+\varepsilon)$-competitive algorithm with $O(\varepsilon^{-4}\log n)$ amortized recourse has been obtained~\cite{DasRaghvendraSeth2026}.
These results show that logarithmic amortized recourse allows a constant competitive ratio, which is impossible when assignments are irrevocable.
We address whether the amortized recourse can be reduced to $o(\log n)$ while maintaining a constant competitive ratio for general inputs on the line.

\subsection{Main Result}
\label{subsec:main-result}
For every fixed $0<\varepsilon\le1$, we give a deterministic online algorithm that is $(3+\varepsilon)$-competitive and has amortized recourse $O(\sqrt{\log n})$.

To state the main result, let $M_t$ denote the algorithm's matching at time $t$, and let $c(M_t)$ denote its cost.
Let $\OPT_t$ denote the optimal cost of assigning the requests that have arrived by time $t$ to the full server set, and let $\Rec(t)$ denote the cumulative recourse up to time $t$.

\begin{theorem}
  \label{thm:main}
  For every $0<\varepsilon\le1$, there is a deterministic online algorithm for OMM with recourse on the line such that,
  for every input with $n\ge2$ servers and equally many requests and every time $t=1,\ldots,n$,
  \begin{equation}
    \label{eq:main-guarantees}
    \begin{aligned}
      c(M_t)&\le(3+\varepsilon)\OPT_t,\\
      \Rec(t)&=O\!\left(\varepsilon^{-3}t\sqrt{\log n}\right).
    \end{aligned}
  \end{equation}
\end{theorem}

For fixed $\varepsilon$, the amortized recourse is $O_\varepsilon(\sqrt{\log n})$.
Our result improves the dependence of the amortized recourse on $n$ from $O(\log n)$ to $O(\sqrt{\log n})$,
while limiting the increase over the competitive ratio of $3$ in~\cite{GuptaKrishnaswamySandeep2020} to an arbitrarily small $\varepsilon$.

\subsection{Related Work}
\label{subsec:related-work}

\paragraph{OMM on general metrics.}
OMM was independently introduced in~\cite{KalyanasundaramPruhs1993,KhullerMitchellVazirani1994},
which established that the optimal competitive ratio for deterministic algorithms on general metrics is $2n-1$.
For randomized algorithms, \cite{MeyersonNanavatiPoplawski2006} first achieved a polylogarithmic competitive ratio of $O(\log^3 n)$,
and \cite{BansalBuchbinderGuptaNaor2014} improved it to $O(\log^2 n)$.
An $\Omega(\log n)$ lower bound is also known for randomized algorithms~\cite{MeyersonNanavatiPoplawski2006}.

\paragraph{OMM on the line.}
On the line, an $O(\log n)$-competitive randomized algorithm is known~\cite{GuptaLewi2012}.
For deterministic algorithms, \cite{AntoniadisEtAl2019} first achieved an $o(n)$ competitive ratio.
Subsequently, the competitive ratio of the RM algorithm was shown to be $O(\log^2 n)$~\cite{NayyarRaghvendra2017},
and was further improved to $O(\log n)$~\cite{Raghvendra2018}.
As for lower bounds, \cite{AntoniadisFischerToennis2018} showed an $\Omega(\log n)$ lower bound for algorithms satisfying conditions on the locality of the information used for assignment decisions and on left-right symmetry,
while \cite{PesericoScquizzato2021} showed an $\Omega(\sqrt{\log n})$ lower bound for every randomized algorithm.

\paragraph{Stochastic arrival models.}
Several studies impose stochastic assumptions on the arrival order or generation of requests.
In the random-order model, an adversary determines the set of requests and their arrival order is chosen uniformly at random.
An $O(\log n)$-competitive algorithm and a matching lower bound have been shown for this model on general metrics~\cite{Raghvendra2016}.
For the model in which requests are drawn independently from a known common distribution,
\cite{GuptaEtAl2019} proposed the Fair-Bias algorithm and showed that it is $O((\log\log\log n)^2)$-competitive on general metrics and $O(1)$-competitive on tree metrics.
For the model in which the distribution is unknown and no samples are given in advance,
\cite{Harada2026} gave a way to transfer the competitive guarantee of Fair-Bias with a constant-factor loss,
obtaining competitive ratios of the same order as in the known-distribution model.
Recently, Fair-Bias has been shown to be $O(1)$-competitive on general metrics as well~\cite{FakcharoenpholEtAl2026,FanKang2026,BansalEtAl2026}.
These results yield $O(1)$-competitive algorithms on general metrics for both known and unknown distributions.

\paragraph{OMM with recourse.}
\cite{GuptaKrishnaswamySandeep2020} gave a deterministic algorithm that is $O(\log n)$-competitive on general metrics and changes the assignment of each request at most $O(\log n)$ times.
They also gave a deterministic $3$-competitive algorithm with $O(\log n)$ amortized recourse on the line.

Independently, \cite{MegowNoelke2025} used an approach based on the RM algorithm to obtain an $O(1)$-competitive algorithm with $O(\log n)$ amortized recourse on the line.
By choosing a parameter $h$ in the range $1\le h\le\log n$,
they also obtained a tradeoff between a competitive ratio of $O(h)$ and amortized recourse $O((\log n)/h)$.
Furthermore, for inputs in which there is at least one server between any two requests,
they gave a $(1+\varepsilon)$-competitive algorithm that changes the assignment of each request at most $O(\varepsilon^{-2})$ times.

Recently, \cite{DasRaghvendraSeth2026} gave a $(1+\varepsilon)$-competitive algorithm with $O(\varepsilon^{-4}\log n)$ amortized recourse for general inputs on the line.
In this paper, for every fixed $0<\varepsilon\le1$,
we give a deterministic online algorithm that is $(3+\varepsilon)$-competitive and has amortized recourse $O(\sqrt{\log n})$.
This improves the dependence of the amortized recourse on $n$ while maintaining a constant competitive ratio.

\paragraph{Other related work.}
The idea of improving solution quality by allowing recourse has also been studied in online optimization problems other than OMM.
For example, \cite{BernsteinHolmRotenberg2019} showed that a maximum-cardinality matching can be maintained with $O(\log^2 n)$ amortized reassignments per vertex arrival in a model where vertices on one side of a bipartite graph arrive sequentially.
Also, \cite{GuGuptaKumar2016} achieved a constant competitive ratio for the online Steiner tree problem by allowing at most one edge swap per vertex arrival.

As an extension of OMM, OMM with predictions about request assignments or locations has been studied~\cite{AntoniadisEtAl2020,YangYu2026}.
These studies give algorithms that improve the competitive ratio when predictions are accurate while maintaining existing competitive guarantees when predictions are inaccurate.
There is also work on evaluating the competitive ratio in terms of the server configuration.
\cite{NayyarRaghvendra2017} let $\mu$ be the maximum ratio of the length of a shortest traveling salesman tour to the diameter over all subsets of the server set,
and showed that the competitive ratio of RM is at most $O(\mu\log^2 n)$.
When $n$ servers are located at $m<n$ points in the metric space,
deterministic $O(m)$-competitive algorithms are also known~\cite{HaradaItoh2026,ArndtEtAl2026,SethEtAl2026,Jeang2026}.

\subsection{Technical Overview}
\label{subsec:overview}
Our algorithm is based on the RM algorithm of Raghvendra~\cite{Raghvendra2016}.
In addition to its output matching, RM maintains an auxiliary matching $M_i^{\mathrm{aux}}$ and dual variables associated with each request and each server.
Fix a parameter $\tau>1$. Whenever a new request $r_i$ arrives, RM updates the dual variables to find an augmenting path $P_i$ with respect to $M_{i-1}^{\mathrm{aux}}$ that starts at $r_i$ and minimizes a quantity called the $\tau$-net cost.
This quantity is $\tau$ times the sum of the costs of the edges added by the update along the augmenting path, minus the sum of the costs of the edges removed.
RM assigns $r_i$ to the unused server at the end of $P_i$ and updates the auxiliary matching by taking the symmetric difference with $P_i$:
\[
  M_i^{\mathrm{aux}}=M_{i-1}^{\mathrm{aux}}\triangle P_i.
\]
The cost of the auxiliary matching remains at most $\tau$ times the optimal cost for the requests that have arrived.
However, an update of the auxiliary matching may change the assignments of many previous requests.

Raghvendra~\cite{Raghvendra2018} showed that RM is $O(\log n)$-competitive on the line by representing its search for servers through intervals on the line.
Each request $r$ is associated with an interval centered at $r$, whose radius is proportional to the largest value that the dual variable associated with $r$ has attained so far.
Intuitively, this interval represents the range in which $r$ has searched for a server so far.
Taking the union of these intervals over the requests involved in the search for the augmenting path $P_i$ gives the search interval of $r_i$.

Taking the union of past search intervals gives a collection of disjoint intervals on the line.
Whenever a new search interval is added, the intervals that intersect it are merged into one.
Raghvendra assigned levels to the resulting intervals by grouping their lengths into scales that differ by a fixed multiplicative factor.
By treating intervals that are sufficiently short relative to the optimal cost together, the number of levels needed to bound the cost becomes $O(\log n)$.
Bounding the cost at each level and summing these bounds is the basis of the competitive analysis.

Megow--N\"olke~\cite{MegowNoelke2025} used this structure of intervals and levels to give an algorithm that performs reassignments based on the auxiliary matching in batches.
The idea is to update the assignments of the requests in an interval in response to changes in its level.
By increasing the interval between updates to handle changes of $h$ levels at a time, they achieved a competitive ratio of $O(h)$ and amortized recourse $O((\log n)/h)$ for $1\le h\le\log n$.
Reducing the update frequency decreases recourse, but the assignment cost incurred while waiting for an update affects the competitive ratio.

In this work, we define levels using both the length of an interval and the optimal cost for its request set, and group $h$ consecutive levels into a block.
We update assignments in batches when the interval containing a request moves to a different block.
In addition, we rebuild assignments within the same block in response to increases in assignment cost.
The main point of our work is to control the competitive ratio through this additional rebuilding while bounding the number of reassignments caused by rebuilding by $O_\varepsilon(h)$ per request.

By fixing edges in the output of RM whose costs are sufficiently small relative to the optimal cost, we can restrict the range of levels over which reassignments need to be considered to $O_\varepsilon(\log n)$ for each request.
Consequently, the updates performed when the containing interval moves to a different block contribute $O_\varepsilon((\log n)/h)$ amortized recourse.
Thus, while keeping the competitive ratio at most $3+\varepsilon$, we can bound the amortized recourse by
\[
  O_\varepsilon\!\left(h+\frac{\log n}{h}\right).
\]
Increasing $h$ reduces the frequency of batched updates but increases the upper bound on the number of reassignments caused by the additional rebuilding.
Choosing $h=\lceil\sqrt{\log_2 n}\rceil$ to balance these two terms yields the main result.

\section{Preliminaries}
\label{sec:preliminaries}

\subsection{Problem Setting and Basic Notation}
\label{subsec:model}

In online metric matching (OMM) on the line,
$n$ requests $r_1,\ldots,r_n$ arrive sequentially and must be assigned to $n$ servers located on the line.
Throughout, we assume $n\ge2$.
Let $S$ be the server set. The positions of all servers are given in advance.
The position of each request, on the other hand, is revealed only upon its arrival.
When request $r_t$ arrives at time $t$, an online algorithm must immediately assign it
to a server to which no other request is currently assigned.
This choice can use only the information available at that time.
Once an assignment is made, it cannot be changed later.

Each server and each request has a real coordinate, for which we use the same symbol.
Distinct servers or requests are allowed to occupy the same position.
The cost of assigning request $r$ to server $s$ is $c(r,s):=|r-s|$.
Let $R_t:=\{r_1,\ldots,r_t\}$ be the set of requests that have arrived by time $t$.
Their assignment is represented by an injection $M_t:R_t\to S$, which we call a matching.
Here, $M_t(r)$ is the server assigned to request $r$ at time $t$.
The cost of this matching is
\[
  c(M_t):=\sum_{r\in R_t}c(r,M_t(r)).
\]
The objective of OMM is to minimize the total assignment cost $c(M_n)$ of all requests.

Let $\OPT_t$ be the minimum cost of assigning the arrived request set $R_t$ to the full server set $S$.
An algorithm is said to be $\alpha$-competitive if, for every input and each time $t=1,\ldots,n$,
\begin{equation}
  \label{eq:competitive-ratio}
  c(M_t)\le\alpha\OPT_t.
\end{equation}

In OMM with recourse, which we consider in this paper,
the assignments of previous requests may be changed when a request arrives.
We again write $M_t$ for the matching after processing the arrival at time $t$,
and evaluate its cost at each time using the competitive ratio defined above.
We define the number of previous requests whose assignments change at time $t$ by
\begin{equation}
  \label{eq:one-step-recourse}
  \rec_t:=\#\{j<t:M_t(r_j)\ne M_{t-1}(r_j)\}.
\end{equation}
Here, $M_0\coloneqq\varnothing$.
The cumulative recourse up to time $t$ is defined as
\begin{equation}
  \label{eq:cumulative-recourse}
  \Rec(t):=\sum_{i=1}^{t}\rec_i.
\end{equation}
The initial assignment of a new request does not count toward recourse.
We say that the amortized recourse is at most $g(n)$ if
$\Rec(t)\le t\,g(n)$ for every input and each time $t=1,\ldots,n$.

We now introduce notation used in the algorithm and its analysis.
We write $\dom M$ for the set of requests assigned by a matching $M$.
We also identify $M$ with the edge set $\{(r,M(r)):r\in\dom M\}$.
For a matching $M$ and a request set $R'$, define
\begin{equation}
  \label{eq:restriction-image}
  M|_{R'}:=\{(r,s)\in M:r\in R'\},
  \qquad
  M(R'):=\{s:\exists r\in R',\ (r,s)\in M\}.
\end{equation}
These denote, respectively, the restriction to requests in $R'$ and the set of servers assigned to those requests.
For an edge set $E$, such as a matching or a path, we also write its cost as
\[
  c(E):=\sum_{(r,s)\in E}c(r,s).
\]

For a request set $R'\subseteq R_n$ and a server set $S'\subseteq S$ satisfying $|R'|\le |S'|$,
define the optimal cost of assigning $R'$ to $S'$ by
\begin{equation}
  \label{eq:optimal-cost}
  \OPT(R';S'):=
  \min\{c(M):M:R'\to S'\text{ is injective}\}.
\end{equation}
When the full server set $S$ is available, we abbreviate this as $\OPT(R'):=\OPT(R';S)$.
In particular, $\OPT_t=\OPT(R_t)$.
The optimal cost of the empty request set is $0$.

The optimal cost is monotone with respect to inclusion of request sets:
if $R'\subseteq R''$, then $\OPT(R')\le\OPT(R'')$.
Indeed, restricting an optimal matching for $R''$ to $R'$ yields
a matching for $R'$ without increasing its cost.
Moreover, for pairwise disjoint request sets $R^{(1)},\ldots,R^{(q)}$, we have
\begin{equation}
  \label{eq:opt-disjoint}
  \sum_{j=1}^{q}\OPT(R^{(j)})
  \le
  \OPT\!\left(\bigcup_{j=1}^{q}R^{(j)}\right).
\end{equation}
Restricting an optimal matching for the union to each $R^{(j)}$ gives matchings
whose costs are at least $\OPT(R^{(j)})$ and sum to the original optimal cost.

\subsection{The RM Algorithm and the Auxiliary Matching}
\label{subsec:rm}

Our algorithm internally runs the existing OMM algorithm RM (Robust Matching)
\cite[Section~2.1]{Raghvendra2016}.
In addition to outputting assignments for requests, RM maintains an auxiliary matching used to choose those assignments.
We denote the output of RM at time $t$ by $M_t^{\mathrm{on}}$ and its auxiliary matching by $M_t^{\mathrm{aux}}$.
In $M_t^{\mathrm{on}}$, the assignments of previous requests remain unchanged,
whereas in $M_t^{\mathrm{aux}}$, previous assignments are changed to keep the cost small.
We describe the update rules of RM for a fixed parameter $\tau>1$.

\paragraph{Updating the matching.}
An alternating path with respect to a matching $M$ is a path that does not repeat vertices
and whose edges alternate between belonging and not belonging to $M$.
Such a path is called an augmenting path if it starts at a request with no assigned server and ends at an unused server.
Removing the edges of the augmenting path that belong to $M$ and adding those that do not
assigns a server to its starting request in addition to the previously assigned requests.
The $\tau$-net cost of an augmenting path $P$ with respect to $M$ is defined as
\[
  \phi_\tau^M(P):=\tau c(P\setminus M)-c(P\cap M).
\]
This is $\tau$ times the cost of the edges added by the update,
minus the cost of the edges removed.

When request $r_i$ arrives, RM considers augmenting paths with respect to $M_{i-1}^{\mathrm{aux}}$
from $r_i$ to an unused server.
It chooses a path of minimum $\tau$-net cost, breaking ties by choosing one with the fewest edges
\cite[Section~2]{Raghvendra2018}.
Any remaining ties are broken according to a rule fixed in advance.
Let $P_i$ be the chosen path and $s_i$ its terminal server, and write
\begin{equation}
  \label{eq:rm-net-cost}
  \phi_i:=\phi_\tau^{M_{i-1}^{\mathrm{aux}}}(P_i).
\end{equation}
The auxiliary matching is updated by exchanging edges along $P_i$:
\begin{equation}
  \label{eq:rm-aux-update}
  M_i^{\mathrm{aux}}:=M_{i-1}^{\mathrm{aux}}\mathbin{\triangle}P_i.
\end{equation}
Here, $\triangle$ denotes the symmetric difference of edge sets,
and $M_0^{\mathrm{aux}}:=\varnothing$.

In its output, RM assigns $r_i$ to the terminal server $s_i$ of $P_i$ and leaves all previous assignments unchanged.
Thus, its output at time $t$ is
\begin{equation}
  \label{eq:rm-online-matching}
  M_t^{\mathrm{on}}=\{(r_i,s_i):1\le i\le t\}.
\end{equation}
We call $(r_i,s_i)$ the original edge of request $r_i$.
Since $s_i$ is the only server newly used by the update along the augmenting path,
$M_t^{\mathrm{aux}}$ and $M_t^{\mathrm{on}}$ always use the same server set
\[
  S_t:=\{s_1,\ldots,s_t\}.
\]
Here, $S_0:=\varnothing$.

\paragraph{Updating the dual variables.}
The search for an augmenting path associates a real variable with each request and each server.
These are called dual variables, and their values after processing the arrival at time $i$ are denoted by $y_i(v)$.
RM maintains the following conditions \cite[Section~2.1, Lemmas~4--5 and (I2)]{Raghvendra2016}:
\begin{equation}
  \label{eq:rm-dual-conditions}
  \begin{aligned}
    y_i(r)&\ge0 &&(r\in R_i),\\
    y_i(s)&\le0 &&(s\in S),\\
    y_i(s)&=0 &&(s\in S\setminus S_i),\\
    y_i(r)+y_i(s)&\le\tau c(r,s) &&(r\in R_i,\ s\in S),\\
    y_i(r)+y_i(s)&=c(r,s) &&((r,s)\in M_i^{\mathrm{aux}}).
  \end{aligned}
\end{equation}

The initial value for each server is $y_0(s):=0$. When request $r_i$ arrives,
a new variable is introduced with $y_{i-1}(r_i):=0$.
To search for an augmenting path, we construct a directed graph on $R_i$ and $S$.
For each request $r\in R_i$ and server $s\in S$, we add the following arc.
\begin{itemize}
  \item If $(r,s)\notin M_{i-1}^{\mathrm{aux}}$, add an arc from $r$ to $s$
    of weight $\tau c(r,s)-y_{i-1}(r)-y_{i-1}(s)$.
  \item If $(r,s)\in M_{i-1}^{\mathrm{aux}}$, add an arc from $s$ to $r$
    of weight $0$.
\end{itemize}
By \eqref{eq:rm-dual-conditions}, all these weights are nonnegative.
The weight of a path from $r_i$ to an unused server in this graph equals its $\tau$-net cost
\cite[Lemma~1]{Raghvendra2016}.
Thus, writing $d'_i(v)$ for the shortest distance from $r_i$ to vertex $v$, we have
\begin{equation}
  \label{eq:rm-shortest-distance}
  \phi_i=\min_{s\in S\setminus S_{i-1}}d'_i(s),
\end{equation}
and $P_i$ can be chosen among the paths attaining this shortest distance using the rules above
\cite[Corollary~2]{Raghvendra2016}.

Before exchanging the matching edges, the dual variables are updated to
\begin{equation}
  \label{eq:rm-dual-search-update}
  \begin{aligned}
    \widehat y_i(r)&:=y_{i-1}(r)+\max\{0,\phi_i-d'_i(r)\}
      &&(r\in R_i),\\
    \widehat y_i(s)&:=y_{i-1}(s)-\max\{0,\phi_i-d'_i(s)\}
      &&(s\in S).
  \end{aligned}
\end{equation}
The values immediately after this update are denoted by $\widehat y_i$; in particular, $\widehat y_i(r_i)=\phi_i$.
For each edge $(r,s)\in P_i\setminus M_{i-1}^{\mathrm{aux}}$ newly added by the augmenting path,
we have $\widehat y_i(r)+\widehat y_i(s)=\tau c(r,s)$
\cite[Lemma~4]{Raghvendra2016}.
After updating the matching according to \eqref{eq:rm-aux-update}, we therefore set
\begin{equation}
  \label{eq:rm-dual-correction}
  y_i(r):=\widehat y_i(r)-(\tau-1)c(r,s)
\end{equation}
for these edges, and leave the values of all other requests and all servers at $\widehat y_i$.
This ensures that $y_i(r)+y_i(s)=c(r,s)$ also holds for newly added edges.

The fact that these updates preserve \eqref{eq:rm-dual-conditions} follows from
\cite[Lemmas~4--5 and the proof of (I2)]{Raghvendra2016}.
These conditions also imply that the cost of the auxiliary matching satisfies
\begin{equation}
  \label{eq:rm-aux-cost}
  c(M_i^{\mathrm{aux}})\le\tau\OPT_i
\end{equation}
\cite[Lemma~4]{MegowNoelke2025}.

\subsection{Search Intervals and a Forest Recording Their Merges}
\label{subsec:forest}

In this subsection, we represent the regions searched by RM as intervals on the line and record their merging in a forest.
We later use this forest to specify sets of requests whose assignments are updated together.
The construction of search intervals uses the definitions and properties of Raghvendra \cite[Section~3.3]{Raghvendra2018}.

\paragraph{Search intervals.}
Collect the requests whose dual variables are increased during the search at time $i$, together with the requests on the chosen augmenting path $P_i$, into
\begin{equation}
  \label{eq:search-requests}
  B_i:=\{r\in R_i:d'_i(r)<\phi_i\}
       \cup\{r\in R_i:r\text{ lies on }P_i\}.
\end{equation}
For an arrived request $r$, write the maximum value attained by its dual variable so far as
\begin{equation}
  \label{eq:max-dual}
  Y_i(r):=\max\{\widehat y_j(r):1\le j\le i,\ r\in R_j\}.
\end{equation}
Since request dual variables can only decrease after each search,
this maximum is attained among the values $\widehat y_j(r)$ immediately after the searches.

We write $\partial I$ and $\overline I$ for the boundary and closure, respectively, of a set $I\subseteq\mathbb R$.

The following intervals centered at request $r$ are called its open span and closed span, respectively, at time $i$:
\begin{equation}
  \label{eq:spans}
  \begin{aligned}
    \mathrm{span}_i(r)
      &:=\left(r-\frac{Y_i(r)}{\tau},\ r+\frac{Y_i(r)}{\tau}\right),\\
    \overline{\mathrm{span}}_i(r)
      &:=\left[r-\frac{Y_i(r)}{\tau},\ r+\frac{Y_i(r)}{\tau}\right].
  \end{aligned}
\end{equation}
When $Y_i(r)=0$, the open span is empty and the closed span is the singleton $\{r\}$.

The union of the closed spans of the requests in $B_i$,
\[
  \bigcup_{r\in B_i}\overline{\mathrm{span}}_i(r),
\]
is a single closed interval \cite[Lemma~6]{Raghvendra2018}. Define the search interval at time $i$ by
\begin{equation}
  \label{eq:search-interval}
  I_i:=\operatorname{int}\left(
    \bigcup_{r\in B_i}\overline{\mathrm{span}}_i(r)\right),
\end{equation}
where $\operatorname{int}$ denotes the interior of a set.
As an exception, precisely when RM assigns $r_i$ to $s_i$ at cost $0$,
we set $I_i:=\{r_i\}=\{s_i\}$.

The same argument as in Raghvendra \cite[Lemma~6]{Raghvendra2018} shows that
the search interval contains all requests in $B_i$. Moreover, by \eqref{eq:search-interval},
the open span of every $u\in B_i$ is contained in $I_i$. Thus,
\begin{equation}
  \label{eq:search-inclusions}
  B_i\subseteq I_i,
  \qquad
  \mathrm{span}_i(u)\subseteq I_i\quad(u\in B_i).
\end{equation}
In particular, $r_i$ and the requests on $P_i$ are located in $I_i$.
Furthermore, the interior of $I_i$ contains no server that is unused immediately before the arrival of $r_i$
\cite[Lemma~6]{Raghvendra2018}. That is,
\begin{equation}
  \label{eq:search-no-free-server}
  S\cap\operatorname{int}I_i\subseteq S_{i-1}.
\end{equation}
The chosen server $s_i$ lies at an endpoint of $I_i$
\cite[Lemma~6]{Raghvendra2018}. In our notation,
\begin{equation}
  \label{eq:search-boundary}
  s_i\in\partial I_i\subseteq\overline{I_i}.
\end{equation}

\paragraph{A forest recording interval merges.}
We construct a rooted forest $\mathcal T_t=(R_t,A_t)$,
where $A_t$ is the set of edges directed from parents to children.
We write $\operatorname{Roots}(\mathcal T_t)$ for the roots of $\mathcal T_t$, namely, the nodes with no parent.
We also write $\operatorname{ch}(r)$ for the set of children of node $r$.
Each node $r$ is associated with an open interval or singleton $I(r)$.
The forest and $I(r)$ are defined as follows.

\begin{figure}[tbp]
  \centering
  \begin{tikzpicture}[x=0.55cm,y=0.65cm,line width=0.6pt,
      every node/.style={font=\small}]
    \node[anchor=east] at (-0.7,3.0) {$t=3$};
    \draw (0,3.5)--(2,3.5);
    \draw[fill=white] (0,3.5) circle[radius=2pt];
    \draw[fill=white] (2,3.5) circle[radius=2pt];
    \node at (1,3.95) {$I(r_1)$};
    \draw (3,2.9)--(5,2.9);
    \draw[fill=white] (3,2.9) circle[radius=2pt];
    \draw[fill=white] (5,2.9) circle[radius=2pt];
    \node at (4,3.35) {$I(r_2)$};
    \draw (8,2.3)--(10,2.3);
    \draw[fill=white] (8,2.3) circle[radius=2pt];
    \draw[fill=white] (10,2.3) circle[radius=2pt];
    \node at (9,2.75) {$I(r_3)$};
    \node[anchor=east] at (-0.7,1.5) {$I_4$};
    \draw[dashed] (0.5,1.5)--(6,1.5);
    \draw[fill=white] (0.5,1.5) circle[radius=2pt];
    \draw[fill=white] (6,1.5) circle[radius=2pt];
    \node[anchor=east] at (-0.7,0.5) {$t=4$};
    \draw[thick] (0,0.5)--(6,0.5);
    \draw[fill=white] (0,0.5) circle[radius=2pt];
    \draw[fill=white] (6,0.5) circle[radius=2pt];
    \node at (3,-0.05) {$I(r_4)$};
    \draw (8,0.5)--(10,0.5);
    \draw[fill=white] (8,0.5) circle[radius=2pt];
    \draw[fill=white] (10,0.5) circle[radius=2pt];
    \node at (9,-0.05) {$I(r_3)$};
    \node at (14.2,3.95) {$\mathcal T_4$};
    \node[draw,circle,inner sep=3pt] (r4) at (13,2.6) {$r_4$};
    \node[draw,circle,inner sep=3pt] (r1) at (11.8,0.9) {$r_1$};
    \node[draw,circle,inner sep=3pt] (r2) at (14.2,0.9) {$r_2$};
    \node[draw,circle,inner sep=3pt] (r3) at (16.4,2.6) {$r_3$};
    \draw[->] (r4)--(r1);
    \draw[->] (r4)--(r2);
  \end{tikzpicture}
  \caption{An example of merging at time $4$. Since the search interval $I_4$ intersects $I(r_1)$ and $I(r_2)$,
    $r_1,r_2$ become children of the new node $r_4$. The interval $I(r_3)$ does not intersect $I_4$, so $r_3$ remains a root.}
  \label{fig:interval-forest}
\end{figure}
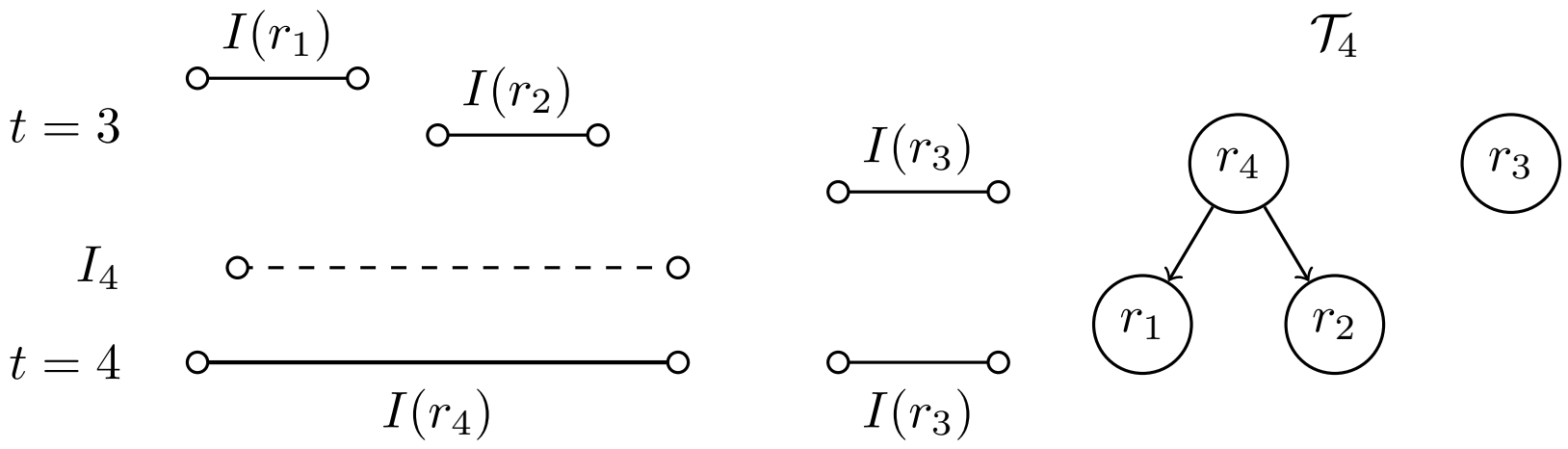

At time $1$, we create a forest consisting of the single node $r_1$,
\[
  \mathcal T_1:=(\{r_1\},\varnothing),
\]
and set $I(r_1):=I_1$.
At each subsequent time $i=2,\ldots,n$, we create a new node $r_i$.
Among the roots immediately before its arrival, those whose intervals intersect $I_i$ become children of $r_i$, forming the set
\begin{equation}
  \label{eq:forest-children}
  \operatorname{ch}(r_i)
  :=\{r\in\operatorname{Roots}(\mathcal T_{i-1}):I_i\cap I(r)\ne\varnothing\}.
\end{equation}
The interval associated with the new node and the edge set of the forest are defined, respectively, by
\begin{align}
  I(r_i)&:=I_i\cup\bigcup_{r\in\operatorname{ch}(r_i)}I(r),
    \label{eq:node-interval}\\
  A_i&:=A_{i-1}\cup\{(r_i,r):r\in\operatorname{ch}(r_i)\}.
    \label{eq:forest-edges}
\end{align}
The roots made children of $r_i$ cease to be roots, while all other roots remain, so
\begin{equation}
  \label{eq:forest-roots}
  \operatorname{Roots}(\mathcal T_i)
  =\bigl(\operatorname{Roots}(\mathcal T_{i-1})\setminus\operatorname{ch}(r_i)\bigr)
    \cup\{r_i\}.
\end{equation}
Figure~\ref{fig:interval-forest} illustrates this update.
A node corresponding to the new request $r_i$ is created even if the shape of the interval does not change.

By \eqref{eq:forest-children}, $r$ does not become a child of $r_i$ unless $I_i$ and $I(r)$ actually intersect.
For example, $r$ does not become a child of $r_i$ if both sets are open intervals that only touch at an endpoint,
or if one is an open interval and the other is a singleton consisting of one of its endpoints.

\paragraph{Requests and servers associated with subtrees.}
Let $R(r)$ denote the request set consisting of node $r$ itself and its descendants.
In particular, when a new node is created,
\begin{equation}
  \label{eq:subtree-requests}
  R(r_i)=\{r_i\}\cup\bigcup_{r\in\operatorname{ch}(r_i)}R(r).
\end{equation}
We also collect the servers assigned by the original edges of the requests in this subtree, defining
\begin{equation}
  \label{eq:subtree-servers}
  S(r):=\{s_j:r_j\in R(r)\}.
\end{equation}
Since no descendants are added to a node after it is created,
$R(r)$, $S(r)$, and $I(r)$ are determined when the node is created and remain unchanged thereafter.

The symbols $\sqcup$ and $\bigsqcup$ denote disjoint union.
These sets and intervals satisfy the following properties.

\begin{lemma}
  \label{lem:forest-structure}
  The following hold.
  \begin{enumerate}
    \item At each time $t=1,\ldots,n$, the request sets and server sets associated with the roots
      partition $R_t$ and $S_t$, respectively. That is,
      \begin{equation}
        \label{eq:root-partitions}
        R_t=\bigsqcup_{r\in\operatorname{Roots}(\mathcal T_t)}R(r),
        \qquad
        S_t=\bigsqcup_{r\in\operatorname{Roots}(\mathcal T_t)}S(r).
      \end{equation}
    \item If node $q$ is $r$ itself or a descendant of $r$, then
      \begin{equation}
        \label{eq:subtree-nesting}
        R(q)\subseteq R(r),\qquad
        S(q)\subseteq S(r),\qquad
        I(q)\subseteq I(r).
      \end{equation}
      If two distinct nodes $r$ and $q$ are not in an ancestor--descendant relation, then
      \begin{equation}
        \label{eq:subtree-disjointness}
        R(r)\cap R(q)=\varnothing,\qquad
        S(r)\cap S(q)=\varnothing,\qquad
        I(r)\cap I(q)=\varnothing.
      \end{equation}
    \item For every node $r$,
      \[
        R(r)\subseteq I(r),\qquad S(r)\subseteq\overline{I(r)}.
      \]
    \item At each time $t=1,\ldots,n$, every root $r\in\operatorname{Roots}(\mathcal T_t)$ satisfies
      \[
        \mathrm{span}_t(u)\subseteq I(r)\qquad(u\in R(r)).
      \]
    \item At each time $i=1,\ldots,n$,
      \begin{equation}
        \label{eq:node-interval-boundary}
        S\cap\operatorname{int}I(r_i)\subseteq S(r_i)\setminus\{s_i\}\subseteq S_{i-1},
        \qquad
        s_i\in\partial I(r_i).
      \end{equation}
  \end{enumerate}
\end{lemma}

\begin{proof}
Items (1)--(3) are immediate from the construction of the forest, the definitions of $R(r)$, $S(r)$, and $I(r)$, and \eqref{eq:search-inclusions} and \eqref{eq:search-boundary}.
We prove (4) and (5).

For (4), take a root $r\in\operatorname{Roots}(\mathcal T_t)$ at time $t$ and $u\in R(r)$.
Let $j$ be the first time at which $\widehat y_j(u)=Y_t(u)$.
If $u=r_j$, then $u\in B_j$. Otherwise,
$\widehat y_j(u)>Y_{j-1}(u)\ge y_{j-1}(u)$, so \eqref{eq:rm-dual-search-update} gives $u\in B_j$.
Thus, \eqref{eq:search-inclusions} gives $u\in I_j\subseteq I(r_j)$,
and (3) gives $u\in I(r)$, so $I(r_j)\cap I(r)\ne\varnothing$.
By (2) and the fact that $r$ is a root of $\mathcal T_t$, we have $r_j\in R(r)$, and hence
\[
  \mathrm{span}_t(u)=\mathrm{span}_j(u)\subseteq I_j\subseteq I(r_j)\subseteq I(r).
\]

We prove (5) by induction on time.
For $i=1$, the claim follows from $I(r_1)=I_1$, $S_0=\varnothing$, and \eqref{eq:search-no-free-server} and \eqref{eq:search-boundary}.
Suppose $i\ge2$. The sets $I_i$ and $I(r_j)$ are open intervals or singletons,
and $r_j\in\operatorname{ch}(r_i)$ implies $I_i\cap I(r_j)\ne\varnothing$. Thus, \eqref{eq:node-interval} gives
\[
  \operatorname{int}I(r_i)
  =\operatorname{int}I_i
   \cup\bigcup_{r_j\in\operatorname{ch}(r_i)}\operatorname{int}I(r_j).
\]
Since each $r_j\in\operatorname{ch}(r_i)$ satisfies $j<i$, the induction hypothesis gives
\[
  S\cap\operatorname{int}I(r_j)\subseteq S(r_j)\setminus\{s_j\}\subseteq S_{i-1}.
\]
Together with \eqref{eq:search-no-free-server}, this yields $S\cap\operatorname{int}I(r_i)\subseteq S_{i-1}$.
On the other hand, \eqref{eq:search-boundary} gives $s_i\in\overline{I_i}\subseteq\overline{I(r_i)}$.
Since $s_i\notin S_{i-1}$, the property just proved implies $s_i\notin\operatorname{int}I(r_i)$,
and therefore $s_i\in\partial I(r_i)$.

Take any $s\in S\cap\operatorname{int}I(r_i)$.
Since $s\in S_{i-1}\subseteq S_i$, item (1) gives a root $r_k\in\operatorname{Roots}(\mathcal T_i)$ such that $s\in S(r_k)$.
By (3), $s\in\overline{I(r_k)}$.
If $r_k\ne r_i$, then (2) gives $I(r_i)\cap I(r_k)=\varnothing$, and hence
\[
  \operatorname{int}I(r_i)\cap\overline{I(r_k)}=\varnothing,
\]
contradicting $s\in\operatorname{int}I(r_i)\cap\overline{I(r_k)}$. Thus, $r_k=r_i$ and $s\in S(r_i)$.
Since $s\ne s_i$, we obtain $s\in S(r_i)\setminus\{s_i\}$.
\end{proof}

\paragraph{Correspondence between the forest and the auxiliary matching.}
The auxiliary matching decomposes into matchings between the request set and server set associated with each root.

\begin{lemma}
  \label{lem:forest-matching}
  At each time $t=1,\ldots,n$, for every root $r\in\operatorname{Roots}(\mathcal T_t)$,
  the restriction of $M_t^{\mathrm{aux}}$ to $R(r)$ is a matching between $R(r)$ and $S(r)$.
  Moreover, at each time $i=2,\ldots,n$, if a root $r$ at time $i-1$ does not belong to $\operatorname{ch}(r_i)$, then
  \[
    M_i^{\mathrm{aux}}\big|_{R(r)}=M_{i-1}^{\mathrm{aux}}\big|_{R(r)}.
  \]
\end{lemma}

\begin{proof}
We use induction on time. The case $t=1$ is immediate because $M_1^{\mathrm{aux}}=\{(r_1,s_1)\}$.
Suppose $i\ge2$. Consider an existing request $u$ on the augmenting path $P_i$,
and let $q$ be the root of the tree containing $u$ at time $i-1$.
By \eqref{eq:search-inclusions} and Lemma~\ref{lem:forest-structure}(3),
we have $u\in I_i\cap I(q)$, and thus $q\in\operatorname{ch}(r_i)$. Therefore,
\[
  \{u\in R_{i-1}:u\text{ lies on }P_i\}
  \subseteq\bigcup_{q\in\operatorname{ch}(r_i)}R(q).
\]
By the update rule \eqref{eq:rm-aux-update}, if a root $r$ at time $i-1$ does not belong to $\operatorname{ch}(r_i)$,
the assignments of the requests in $R(r)$ do not change. Moreover, since $s_i$ is the only newly used server,
the induction hypothesis and the definition of $S(r_i)$ imply $M_i^{\mathrm{aux}}(R(r_i))=S(r_i)$.
\end{proof}

\subsection{Optimal Costs and Stored Matchings for Subtrees}
\label{subsec:saved-matchings}

To later reassign the requests in a subtree together,
we store the restriction of the auxiliary matching to the requests in $R(r_i)$ when each node $r_i$ is created.
We write this as
\begin{equation}
  \label{eq:saved-matching}
  N^{r_i}:=M_i^{\mathrm{aux}}\big|_{R(r_i)}.
\end{equation}
By Lemma~\ref{lem:forest-matching}, $N^{r_i}$ is a matching between $R(r_i)$ and $S(r_i)$.
It remains unchanged by subsequent updates to the auxiliary matching.
Lemma~\ref{lem:forest-matching} also implies that the assignments of requests in $R(r_i)$ in the auxiliary matching remain unchanged while node $r_i$ is a root.
Thus, for every root $r\in\operatorname{Roots}(\mathcal T_t)$ at any time $t$,
\begin{equation}
  \label{eq:saved-matching-root}
  M_t^{\mathrm{aux}}\big|_{R(r)}=N^r.
\end{equation}

We bound the cost of the stored matching $N^r$ in terms of the optimal cost $\OPT(R(r))$ for the request set $R(r)$.
This optimal cost allows the use of the full server set $S$, rather than only $S(r)$.
As in Raghvendra \cite[Lemma~8]{Raghvendra2018}, the proof of the following lemma uses dual variables.

\begin{lemma}[Cost of stored matchings]
  \label{lem:saved-matching-cost}
  For every node $r$,
  \begin{equation}
    \label{eq:saved-matching-cost}
    \OPT(R(r))\le c(N^r)\le\tau\OPT(R(r)).
  \end{equation}
\end{lemma}

\begin{proof}
The first inequality is immediate because $N^r$ is a matching between $R(r)$ and $S(r)$.
We prove the second inequality.
For a node $r_i$, let $M^*$ be an optimal matching assigning $R(r_i)$ to $S$.
For any edge $(u,s)\in M^*$ with $s\in S(r_i)$, \eqref{eq:rm-dual-conditions} gives
\[
  y_i(u)+y_i(s)\le\tau c(u,s).
\]
If $s\notin S(r_i)$, then Lemma~\ref{lem:forest-structure}(5) gives $s\notin\operatorname{int}I(r_i)$.
By Lemma~\ref{lem:forest-structure}(4), $\mathrm{span}_i(u)\subseteq I(r_i)$,
and since $\mathrm{span}_i(u)$ is open, $\mathrm{span}_i(u)\subseteq\operatorname{int}I(r_i)$.
Thus, $s\notin\mathrm{span}_i(u)$, and the definition of the open span gives
\[
  y_i(u)\le Y_i(u)\le\tau c(u,s).
\]

Since $N^{r_i}\subseteq M_i^{\mathrm{aux}}$, \eqref{eq:rm-dual-conditions} gives
\[
  c(N^{r_i})=\sum_{u\in R(r_i)}y_i(u)+\sum_{s\in S(r_i)}y_i(s).
\]
Noting that $y_i(s)\le0$ for every server $s$ and that $M^*$ assigns all requests in $R(r_i)$, the two inequalities above yield
\begin{align*}
  c(N^{r_i})
  &\le \sum_{u\in R(r_i)}y_i(u)
     +\sum_{s\in S(r_i)\cap M^*(R(r_i))}y_i(s)\\
  &=\sum_{\substack{(u,s)\in M^*\\s\in S(r_i)}}(y_i(u)+y_i(s))
     +\sum_{\substack{(u,s)\in M^*\\s\notin S(r_i)}}y_i(u)\\
  &\le\tau c(M^*)=\tau\OPT(R(r_i)).
\end{align*}
\end{proof}

A set of nodes in the forest is called a chain if every two distinct nodes are in an ancestor--descendant relation,
and an antichain if no two distinct nodes are in such a relation.
For an antichain $\mathcal V$, Lemma~\ref{lem:forest-structure}(2) implies that
the sets $R(r)$ ($r\in\mathcal V$) are pairwise disjoint, as are the sets $S(r)$ ($r\in\mathcal V$).
Consequently, $\bigcup_{r\in\mathcal V}N^r$ is a matching, and
Lemma~\ref{lem:saved-matching-cost} and \eqref{eq:opt-disjoint} give
\begin{equation}
  \label{eq:saved-matching-antichain-cost}
  c\!\left(\bigcup_{r\in\mathcal V}N^r\right)
  =\sum_{r\in\mathcal V}c(N^r)
  \le\tau\sum_{r\in\mathcal V}\OPT(R(r))
  \le\tau\OPT\!\left(\bigcup_{r\in\mathcal V}R(r)\right).
\end{equation}

\section{Algorithm}
\label{sec:algorithm}

\subsection{Partial Rebuilding Based on Cost}
\label{subsec:rebuilding}

As we add the original edges of RM one by one, we replace the assignments of requests in a subtree whose cost exceeds a threshold with the stored matching.
We call the matching maintained by this rule the \emph{base matching} and denote it at time $t$ by $M_t^{\mathrm{base}}$.
The base matching is used to construct the output $M_t$ in Section~\ref{subsec:update-rule}.

Fix a parameter $\beta>\tau$.
After updating RM and the forest upon the arrival of request $r_t$, we first set
\begin{equation}
  \label{eq:base-before-rebuilding}
  M_t^{-}:=M_{t-1}^{\mathrm{base}}\cup\{(r_t,s_t)\},
\end{equation}
where $M_0^{\mathrm{base}}\coloneqq\varnothing$.
Next, if the new root $r_t$ satisfies
\begin{equation}
  \label{eq:rebuilding-condition}
  c\!\left(M_t^{-}\big|_{R(r_t)}\right)
  >\beta\OPT(R(r_t)),
\end{equation}
we replace the assignments of requests in $R(r_t)$ with $N^{r_t}$ and set
\begin{equation}
  \label{eq:base-rebuilding}
  M_t^{\mathrm{base}}:=
  \left(M_t^{-}\big|_{R_t\setminus R(r_t)}\right)\cup N^{r_t}.
\end{equation}
We call this replacement \emph{rebuilding}.
If \eqref{eq:rebuilding-condition} does not hold, we set $M_t^{\mathrm{base}}:=M_t^{-}$.

\begin{lemma}
  \label{lem:base-matching-servers}
  For every time $t=1,\ldots,n$ and every root $r\in\operatorname{Roots}(\mathcal T_t)$,
  the restriction of $M_t^{\mathrm{base}}$ to $R(r)$ is a matching between $R(r)$ and $S(r)$.
  Consequently, $M_t^{\mathrm{base}}$ is a matching between $R_t$ and $S_t$.
\end{lemma}

\begin{proof}
We prove the claim by induction on time. For $t=1$, it is immediate since $M_1^{\mathrm{base}}=\{(r_1,s_1)\}$.
Suppose that $t\ge2$. By the definitions of $R(r_t),S(r_t)$ and the induction hypothesis,
\[
  M_t^{-}(R(r_t))
  =\{s_t\}\cup\bigcup_{r\in\operatorname{ch}(r_t)}S(r)
  =S(r_t).
\]
Since $N^{r_t}$ is also a matching between $R(r_t)$ and $S(r_t)$,
the claim holds for the new root $r_t$, whether or not rebuilding occurs.
Also, if a root $r$ at time $t-1$ does not belong to $\operatorname{ch}(r_t)$, the assignments of requests in $R(r)$ do not change.
Thus, the claim holds for every root at time $t$.
By Lemma~\ref{lem:forest-structure}(1), the request sets and server sets corresponding to these roots partition $R_t$ and $S_t$, respectively,
so $M_t^{\mathrm{base}}$ is a matching as a whole.
\end{proof}

\subsection{Using Stored Assignments}
\label{subsec:using-saved-matchings}

We construct a matching $N_t$ from the stored matchings $N^r$
to combine with the base matching when constructing the output.
The nodes whose matchings are used are determined by interval lengths and optimal costs.

\paragraph{Levels and block indices.}
We denote the length of the interval $I(r)$ by $|I(r)|$ and define the length of a singleton to be $0$.
Set
\begin{equation}
  \label{eq:length-level-parameter}
  \gamma:=\frac{\tau-1}{36\tau-4},
\end{equation}
and define the \emph{length level} and \emph{cost level} of a node $r$ by
\begin{equation}
  \label{eq:length-cost-levels}
  \ell_{\mathrm{len}}(r):=\left\lfloor\log_{1+\gamma}|I(r)|\right\rfloor,
  \qquad
  \ell_{\mathrm{cost}}(r):=\left\lfloor\log_2\OPT(R(r))\right\rfloor,
\end{equation}
respectively. We call their sum
\begin{equation}
  \label{eq:total-level}
  \rho(r):=\ell_{\mathrm{len}}(r)+\ell_{\mathrm{cost}}(r)
\end{equation}
the \emph{total level}. Furthermore, fix a positive integer $h$ and define the \emph{block index} of a node $r$ by
\begin{equation}
  \label{eq:block-number}
  b(r):=\left\lfloor\frac{\rho(r)}{h}\right\rfloor.
\end{equation}
If the length or optimal cost is $0$, we define the corresponding level to be $-\infty$,
and in this case set $\rho(r)=b(r)=-\infty$.
For an integer $k$, block $k$ groups the $h$ total levels $kh,kh+1,\ldots,kh+h-1$.

\begin{lemma}[Monotonicity of levels and block indices]
  \label{lem:level-monotonicity}
  For nodes $u$ and $r\in R(u)$, the following hold.
  \begin{enumerate}
    \item
      \[
        \ell_{\mathrm{len}}(r)\le\ell_{\mathrm{len}}(u),
        \qquad
        \ell_{\mathrm{cost}}(r)\le\ell_{\mathrm{cost}}(u),
        \qquad
        \rho(r)\le\rho(u),
        \qquad
        b(r)\le b(u).
      \]
    \item If $\rho(r)=\rho(u)\in\mathbb Z$, then
      \[
        \ell_{\mathrm{len}}(r)=\ell_{\mathrm{len}}(u),
        \qquad
        \ell_{\mathrm{cost}}(r)=\ell_{\mathrm{cost}}(u).
      \]
  \end{enumerate}
\end{lemma}

\begin{proof}
By Lemma~\ref{lem:forest-structure}(2), we have $I(r)\subseteq I(u)$ and $R(r)\subseteq R(u)$,
and monotonicity of the optimal cost gives $\OPT(R(r))\le\OPT(R(u))$. The definitions of the levels and block indices yield (1).
Moreover, both the length level and the cost level are nondecreasing toward ancestors. Hence, if $\rho(r)=\rho(u)\ne-\infty$,
their length levels and cost levels must each be equal. This proves (2).
\end{proof}

\paragraph{Selecting stored matchings.}
Consider a root $u\in\operatorname{Roots}(\mathcal T_t)$ at time $t$.
Follow each path from $u$ to a leaf, starting at $u$, and select the first node $r$ satisfying $b(r)<b(u)$, if one exists.
Let $\mathcal V(u)$ be the set of all selected nodes.
Define the set of nodes selected over all roots and the union of the matchings stored at these nodes by
\begin{equation}
  \label{eq:selected-saved-matchings}
  \mathcal V_t:=\bigcup_{u\in\operatorname{Roots}(\mathcal T_t)}\mathcal V(u),
  \qquad
  N_t:=\bigcup_{r\in\mathcal V_t}N^r,
\end{equation}
respectively. By the selection rule, $\mathcal V_t$ is an antichain,
and by Lemma~\ref{lem:forest-structure}(2) and the definition of $N^r$, $N_t$ is a matching.

\begin{lemma}
  \label{lem:selected-saved-matchings}
  For every time $t=1,\ldots,n$, every root $u\in\operatorname{Roots}(\mathcal T_t)$, and every request $r\in R(u)$,
  \begin{equation}
    \label{eq:unspecified-request-block}
    r\notin\dom N_t
    \quad\Longleftrightarrow\quad
    b(r)=b(u).
  \end{equation}
\end{lemma}

\begin{proof}
Fix a root $u$ and a request $r\in R(u)$.
By Lemma~\ref{lem:level-monotonicity}(1), $b(r)\le b(u)$.
If $r\in\dom N_t$, there exists $q\in\mathcal V(u)$ such that $r\in R(q)$.
Thus, by Lemma~\ref{lem:level-monotonicity}(1) and the definition of $\mathcal V(u)$,
\[
  b(r)\le b(q)<b(u).
\]
Conversely, suppose that $b(r)<b(u)$.
Let $q$ be the first node on the path from $u$ to $r$ satisfying $b(q)<b(u)$.
Then $q\in\mathcal V(u)$ and $r\in R(q)$, so $r\in\dom N_t$.
Therefore, $r\in\dom N_t$ is equivalent to $b(r)<b(u)$, which proves the claim.
\end{proof}

\subsection{Fixing Original Edges}
\label{subsec:fixing-edges}

For original edges whose cost is sufficiently small compared with the optimal cost, we retain their assignments in all subsequent outputs.
Fix a parameter $0<\delta\le1$ and define the set of edges fixed at time $t$ by
\begin{equation}
  \label{eq:fixed-original-edges}
  F_t:=\left\{(r_i,s_i):1\le i\le t,\ 
    c(r_i,s_i)\le\frac{\delta\OPT_t}{n}\right\}.
\end{equation}
Since $F_t\subseteq M_t^{\mathrm{on}}$, $F_t$ is a matching.

We say that a request $r_i$ is \emph{fixed} at time $t$ if $r_i\in\dom F_t$.
In Section~\ref{subsec:update-rule}, we construct the output $M_t$ so that each fixed request $r_i$ is assigned to $s_i$.

Since the optimal cost $\OPT_t$ is nondecreasing in time $t$,
\begin{equation}
  \label{eq:fixed-edges-monotonicity}
  F_{t-1}\subseteq F_t\qquad(t=2,\ldots,n).
\end{equation}
Thus, once a request is fixed, its assignment never changes afterward.

\subsection{Combining Assignments and Processing Arrivals}
\label{subsec:update-rule}

We construct the output $M_t$ from the three matchings $M_t^{\mathrm{base}}$, $N_t$, and $F_t$ defined above.
To do so, we define an operation $\mathcal C(M,N)$ that modifies a matching $M$ to include the edges of a specified matching $N$.

\paragraph{An operation for combining assignments.}
Let $M$ be a perfect matching between a request set $R'$ and a server set $S'$.
Let $N$ be a perfect matching between $R''\subseteq R'$ and $S''\subseteq S'$.
We denote by $G(M,N)$ the directed graph with vertex set $R'\sqcup S'$ and arc set
\begin{equation}
  \label{eq:combination-graph}
  \{(r,M(r)):r\in R'\}\cup\{(N(r),r):r\in R''\}.
\end{equation}
That is, the edges of $M$ are directed from requests to servers, and those of $N$ from servers to requests.
Edges common to $M$ and $N$ are also retained as arcs in both directions.

Since each vertex has indegree and outdegree at most one, $G(M,N)$ decomposes into directed path components and directed cycle components.
The starting vertices of the directed path components are exactly $R'\setminus R''$, and their end vertices are exactly $S'\setminus S''$.
Using this graph, define $\mathcal C(M,N)$ by
\begin{equation}
  \label{eq:combination-operation}
  \mathcal C(M,N)(r):=
  \begin{cases}
    N(r) & (r\in R''),\\
    \text{end vertex of the directed path component from $r$} & (r\in R'\setminus R'').
  \end{cases}
\end{equation}
Thus, for a request whose assignment is specified by $N$, we use that assignment;
for every remaining request, we assign the server at the end of the corresponding directed path component.

\begin{lemma}
  \label{lem:combination-feasibility}
  $\mathcal C(M,N)$ is a perfect matching between $R'$ and $S'$,
  and $N\subseteq\mathcal C(M,N)$.
\end{lemma}

\begin{proof}
The directed path components are vertex-disjoint, so the edges joining their starting and end vertices form
a perfect matching between $R'\setminus R''$ and $S'\setminus S''$.
Adding the perfect matching $N$ between $R''$ and $S''$ proves the claim.
\end{proof}

\begin{lemma}[Cost of operation $\mathcal C$]
  \label{lem:combination-cost}
  Let $M$ be a perfect matching between a request set $R'$ and a server set $S'$,
  and let $N$ be a perfect matching between $R''\subseteq R'$ and $S''\subseteq S'$.
  Then
  \begin{equation}
    \label{eq:combination-cost}
    c\bigl(\mathcal C(M,N)\bigr)\le c(M)+2c(N).
  \end{equation}
\end{lemma}

\begin{proof}
$\mathcal C(M,N)$ uses the edges joining the endpoints of the edge-disjoint directed path components
of $G(M,N)$ starting at each $r\in R'\setminus R''$.
By the triangle inequality, the total cost of these edges is at most the sum of the costs of the edges in $M$ and $N$. That is,
\[
  \sum_{r\in R'\setminus R''}c\bigl(r,\mathcal C(M,N)(r)\bigr)
  \le c(M)+c(N).
\]
On the other hand, the assignments on $R''$ agree with $N$ by definition, so
\begin{align*}
  c\bigl(\mathcal C(M,N)\bigr)
  &=\sum_{r\in R'\setminus R''}c\bigl(r,\mathcal C(M,N)(r)\bigr)+c(N)\\
  &\le c(M)+2c(N).
\end{align*}
\end{proof}

We also use the following property to bound recourse in Section~6.

\begin{lemma}
  \label{lem:combination-restriction}
  Suppose that $M(\widetilde R)=\widetilde S$ for $\widetilde R\subseteq R'$ and $\widetilde S\subseteq S'$,
  and that each edge of $N$ joins either $\widetilde R$ to $\widetilde S$
  or $R'\setminus\widetilde R$ to $S'\setminus\widetilde S$.
  Then
  \[
    \mathcal C(M,N)\big|_{\widetilde R}
    =\mathcal C\!\left(M\big|_{\widetilde R},N\big|_{\widetilde R}\right).
  \]
\end{lemma}

\begin{proof}
By assumption, each directed path component of $G(M,N)$ is contained either in $\widetilde R\sqcup\widetilde S$ or in its complement.
The claim therefore follows from the definition of $\mathcal C$.
\end{proof}

\paragraph{Output matching.}
Define the output at time $t$ by
\begin{equation}
  \label{eq:output-matching}
  M_t:=\mathcal C\!\left(\mathcal C(M_t^{\mathrm{base}},N_t),F_t\right).
\end{equation}
We first impose the assignments of $N_t$ on the base matching, and then impose the assignments of $F_t$ on the resulting matching.

By Lemma~\ref{lem:base-matching-servers}, $M_t^{\mathrm{base}}$ is a perfect matching between $R_t$ and $S_t$.
Moreover, both $N_t$ and $F_t$ are matchings joining requests in $R_t$ to servers in $S_t$.
Thus, applying Lemma~\ref{lem:combination-feasibility} twice shows that
$M_t$ is also a perfect matching between $R_t$ and $S_t$, and that $F_t\subseteq M_t$.

\paragraph{Updates at each arrival.}
The procedure upon the arrival of request $r_t$ is summarized as follows.
\begin{enumerate}
  \item Update the auxiliary matching and dual variables of RM, and use the resulting search interval $I_t$ to update the forest $\mathcal T_t$.
    For the new node $r_t$, store the matching $N^{r_t}$ and compute its levels and block index.
  \item Set $M_t^-:=M_{t-1}^{\mathrm{base}}\cup\{(r_t,s_t)\}$, and compute $\OPT_t$ and $F_t$.
  \item Compute $\mathcal V_t$ and $N_t$ from the updated forest.
  \item If \eqref{eq:rebuilding-condition} holds, rebuild;
    otherwise, set $M_t^{\mathrm{base}}:=M_t^-$.
  \item Output $M_t$ as defined in \eqref{eq:output-matching}.
\end{enumerate}
This procedure can be executed deterministically using only the requests that have arrived and the server set given at the outset.

\section{Competitive Analysis}
\label{sec:competitive-analysis}

We first bound the cost of the base matching and the decrease in cost due to rebuilding.

\begin{lemma}[Cost of the base matching]
  \label{lem:base-matching-cost}
  For every time $t=1,\ldots,n$, the following hold.
  \begin{enumerate}
    \item For each root $r\in\operatorname{Roots}(\mathcal T_t)$,
      \begin{equation}
        \label{eq:base-matching-root-cost}
        c\!\left(M_t^{\mathrm{base}}\big|_{R(r)}\right)
        \le\beta\OPT(R(r)).
      \end{equation}
      Consequently, $c(M_t^{\mathrm{base}})\le\beta\OPT_t$.
    \item If rebuilding occurs at time $t$, then
      \begin{equation}
        \label{eq:rebuilding-cost-decrease}
        c\!\left(M_t^-\big|_{R(r_t)}\right)-c(N^{r_t})
        >(\beta-\tau)\OPT(R(r_t)).
      \end{equation}
  \end{enumerate}
\end{lemma}

\begin{proof}
We prove (1). If no rebuilding occurs at time $i$ when node $r_i$ is created,
the cost bound on $R(r_i)$ holds because \eqref{eq:rebuilding-condition} does not hold.
If rebuilding occurs, Lemma~\ref{lem:saved-matching-cost} gives
\[
  c\!\left(M_i^{\mathrm{base}}\big|_{R(r_i)}\right)
  =c(N^{r_i})\le\tau\OPT(R(r_i))\le\beta\OPT(R(r_i)).
\]
By the update rule in Section~\ref{subsec:rebuilding},
the base matching on $R(r_i)$ does not change while $r_i$ remains a root,
so the cost bound holds for every root at every time.

By Lemma~\ref{lem:forest-structure}(1), the request sets corresponding to the roots partition $R_t$.
Thus, \eqref{eq:opt-disjoint} yields
\begin{align*}
  c(M_t^{\mathrm{base}})
  &=\sum_{r\in\operatorname{Roots}(\mathcal T_t)}
    c\!\left(M_t^{\mathrm{base}}\big|_{R(r)}\right)\\
  &\le\beta\sum_{r\in\operatorname{Roots}(\mathcal T_t)}\OPT(R(r))
  \le\beta\OPT_t.
\end{align*}
Part (2) follows immediately from the rebuilding condition~\eqref{eq:rebuilding-condition} and Lemma~\ref{lem:saved-matching-cost}.
\end{proof}

Next, we bound the costs of $N_t$ and $F_t$ and apply Lemma~\ref{lem:combination-cost} to bound the cost of the output.

\begin{lemma}[Cost of the output matching]
  \label{lem:output-cost}
  For every time $t=1,\ldots,n$,
  \begin{equation}
    \label{eq:output-cost}
    c(M_t)\le(\beta+2\tau+2\delta)\OPT_t.
  \end{equation}
\end{lemma}

\begin{proof}
Since $\mathcal V_t$ is an antichain and $\bigcup_{r\in\mathcal V_t}R(r)\subseteq R_t$,
\eqref{eq:saved-matching-antichain-cost} and monotonicity of the optimal cost give
\[
  c(N_t)\le\tau\OPT\!\left(\bigcup_{r\in\mathcal V_t}R(r)\right)
  \le\tau\OPT_t.
\]
Also, $F_t$ consists of at most $t\le n$ edges,
each of cost at most $\delta\OPT_t/n$, so
\[
  c(F_t)\le t\,\frac{\delta\OPT_t}{n}\le\delta\OPT_t.
\]
Therefore, applying Lemma~\ref{lem:combination-cost} twice to \eqref{eq:output-matching}
and using Lemma~\ref{lem:base-matching-cost}(1), we obtain
\begin{align*}
  c(M_t)
  &\le c(M_t^{\mathrm{base}})+2c(N_t)+2c(F_t)\\
  &\le(\beta+2\tau+2\delta)\OPT_t.
\end{align*}
\end{proof}

In Section~\ref{subsec:total-recourse}, taking the recourse bound into account as well, we will choose, for every $0<\varepsilon\le1$,
\[
  \tau:=1+\frac{\varepsilon}{6},\qquad
  \beta:=1+\frac{\varepsilon}{3},\qquad
  \delta:=\frac{\varepsilon}{6}.
\]
This choice satisfies $\tau>1$, $\beta>\tau$, and $0<\delta\le1$,
and gives $\beta+2\tau+2\delta=3+\varepsilon$. Thus, Lemma~\ref{lem:output-cost} shows that
the proposed algorithm is $(3+\varepsilon)$-competitive.

\section{Bounding the Cost of Original Edges at the Same Length Level}
\label{sec:same-level-cost}

To bound the number of rebuildings in Section~\ref{subsec:rebuilding-count}, we bound the cost of original edges added to the base matching,
grouping the nodes by their length levels.
For a node $r$ whose length level is not $-\infty$, define
\begin{equation}
  \label{eq:same-length-level-requests}
  B(r):=\{r'\in R(r):\ell_{\mathrm{len}}(r')=\ell_{\mathrm{len}}(r)\}.
\end{equation}
In this section, we prove the following cost bound.

\begin{lemma}[Cost of original edges at the same length level]
  \label{lem:same-length-level-cost}
  Define the constant $C_0$, which depends only on $\tau$, by
  \begin{equation}
    \label{eq:same-length-level-constant}
    \begin{aligned}
      C_0:={}&\frac{4\tau(5\tau-1)}{\tau-1}
        \left(\frac2\gamma+3\right)(1-2\gamma)\\
      &+4(\tau+1)(1+2\gamma).
    \end{aligned}
  \end{equation}
  For every node $r$ whose length level is not $-\infty$,
  \begin{equation}
    \label{eq:same-length-level-cost}
    \sum_{r_i\in B(r)}c(r_i,s_i)\le C_0\OPT(R(r)).
  \end{equation}
\end{lemma}

We first examine the configuration of the requests and servers corresponding to $B(r)$,
and then bound the changes in cost due to augmenting paths.
Finally, we prove Lemma~\ref{lem:same-length-level-cost} in Section~\ref{subsec:local-comparison}.

\subsection{Configuration of Requests and Servers at the Same Length Level}
\label{subsec:geometry}

The parameter $\gamma$ in \eqref{eq:length-level-parameter} satisfies $0<\gamma<1/8$.
We first state a geometric cost bound for the case in which the servers lie near the two endpoints of an interval.
The following configuration and classification of edges follow Raghvendra~\cite[Section~3.2]{Raghvendra2018}.
For sets $R',S'$ consisting of equal numbers of requests and servers,
the configuration of $R',S'$ is called \emph{$\gamma$-well-separated} if, after some translation of the coordinates,
there exists $\Delta>0$ such that
\begin{equation}
  \label{eq:geometric-configuration}
  \begin{aligned}
    R'&\subseteq[-\gamma\Delta,(1+\gamma)\Delta],\\
    S'&\subseteq[-\gamma\Delta,0]\cup[\Delta,(1+\gamma)\Delta].
  \end{aligned}
\end{equation}
We fix these translated coordinates and $\Delta$ below.
Consider a perfect matching $M$ between $R'$ and $S'$ and define the two intervals
\begin{equation}
  \label{eq:geometric-end-intervals}
  J_{\mathrm L}:=[-\gamma\Delta,\gamma\Delta],
  \qquad
  J_{\mathrm R}:=[(1-\gamma)\Delta,(1+\gamma)\Delta].
\end{equation}
Using these intervals, we classify the edges of $M$ into the following three types.
\begin{itemize}
  \item \emph{Close edges}: edges with both endpoints in $J_{\mathrm L}$ or both endpoints in $J_{\mathrm R}$.
  \item \emph{Far edges}: edges with one endpoint in $J_{\mathrm L}$ and the other in $J_{\mathrm R}$.
  \item \emph{Medium edges}: edges that are neither close nor far.
\end{itemize}
We denote the corresponding edge sets by $M_{\mathrm{close}},M_{\mathrm{far}},M_{\mathrm{med}}$, respectively.
For this configuration, $M$ is called \emph{$\gamma$-well-aligned} if every close edge $(r',s')$ of $M$
satisfies $s'\le r'$ when both endpoints lie in $J_{\mathrm L}$,
and $r'\le s'$ when both endpoints lie in $J_{\mathrm R}$.

\begin{lemma}[{Raghvendra~\cite[Lemma 3]{Raghvendra2018}}]
  \label{lem:geometric-cost}
  Suppose that the configuration of $R',S'$ is $\gamma$-well-separated
  and that a perfect matching $M$ between $R'$ and $S'$ is $\gamma$-well-aligned with respect to this configuration.
  Then
  \begin{equation}
    \label{eq:geometric-cost}
    c(M_{\mathrm{close}})+c(M_{\mathrm{med}})
    \le\left(\frac2\gamma+3\right)\OPT(R';S')
      +\frac{4\gamma}{1-2\gamma}c(M_{\mathrm{far}}).
  \end{equation}
\end{lemma}

We next show that the original edges of the requests in $B(r)$ satisfy the conditions of Lemma~\ref{lem:geometric-cost}.
The following lemma follows by an argument similar to that of Raghvendra~\cite[Lemma~13]{Raghvendra2018}.
Fix a node $r$ whose length level is not $-\infty$.
Let $r_{i_0}$ be the first request to arrive in $B(r)$.
By the definition of the length level, $I(r_{i_0})$ is an open interval, so we translate the coordinates to write $I(r_{i_0})=(0,\Delta)$.

\begin{lemma}
  \label{lem:same-length-level-geometry}
  The set $B(r)$ is a chain in the subtree rooted at $r$. Moreover, for every $r_i\in B(r)$,
  \begin{equation}
    \label{eq:same-length-level-window}
    \overline{I(r_i)}\subseteq[-\gamma\Delta,(1+\gamma)\Delta].
  \end{equation}
  Furthermore, with respect to the coordinates and $\Delta$ fixed above,
  the configuration of $B(r)$ and $\{s_i:r_i\in B(r)\}$ is $\gamma$-well-separated,
  and the matching of original edges $\{(r_i,s_i):r_i\in B(r)\}$ is $\gamma$-well-aligned.
\end{lemma}

\begin{proof}
Let $k:=\ell_{\mathrm{len}}(r)$.
If $B(r)$ contains two nodes neither of which is an ancestor of the other, then Lemma~\ref{lem:forest-structure}(2) implies
that their intervals are disjoint and both are contained in $I(r)$.
Since each interval has length at least $(1+\gamma)^k$, we obtain
\[
  2(1+\gamma)^k\le |I(r)|<(1+\gamma)^{k+1},
\]
contradicting $\gamma<1$. Thus, $B(r)$ is a chain.

Since an ancestor arrives after its descendants, Lemma~\ref{lem:forest-structure}(2) and the definition of the length level imply that, for every $r_i\in B(r)$,
\[
  (0,\Delta)=I(r_{i_0})\subseteq I(r_i),
  \qquad
  |I(r_i)|<(1+\gamma)^{k+1}\le(1+\gamma)\Delta.
\]
Hence, the total length by which $I(r_i)$ extends beyond $(0,\Delta)$ to the left and right is less than $\gamma\Delta$,
which gives \eqref{eq:same-length-level-window}.

By Lemma~\ref{lem:forest-structure}(3) and (5),
$r_i\in I(r_i)$ and $s_i\in\partial I(r_i)$.
Since $I(r_i)$ is an open interval containing $(0,\Delta)$, we have $s_i\notin(0,\Delta)$.
Therefore, \eqref{eq:same-length-level-window} gives
\[
  r_i\in[-\gamma\Delta,(1+\gamma)\Delta],
  \qquad
  s_i\in[-\gamma\Delta,0]\cup[\Delta,(1+\gamma)\Delta],
\]
so the configuration satisfies \eqref{eq:geometric-configuration}.

Furthermore, if $r_i,s_i\in J_{\mathrm L}$, then $s_i\in[-\gamma\Delta,0]$,
and $s_i$ is the left endpoint of $I(r_i)$, so $s_i\le r_i$.
Similarly, if $r_i,s_i\in J_{\mathrm R}$, then $s_i\in[\Delta,(1+\gamma)\Delta]$,
and $s_i$ is the right endpoint of $I(r_i)$, so $r_i\le s_i$.
\end{proof}

\subsection{Bounding Cost Changes Along Augmenting Paths}
\label{subsec:augmenting-cost}
Following Raghvendra~\cite[Section~3.1]{Raghvendra2018},
we classify original edges into two types by comparing the length of the augmenting path $P_i$ with its $\tau$-net cost.
An original edge $(r_i,s_i)$ satisfying
\[
  c(P_i)\le\frac{4}{\tau-1}\phi_i
\]
is called a \emph{short edge}; otherwise, it is called a \emph{long edge}.
This classification differs from the classification into close, far, and medium edges in the previous subsection.
For the same node $r$ as in the previous subsection, we consider the original edges corresponding to $B(r)$.
The following lemma can be proved by an argument similar to that of Raghvendra~\cite[Lemma~13]{Raghvendra2018}.

\begin{lemma}
  \label{lem:far-is-long}
  Among the original edges corresponding to $B(r)$, every far edge is long.
\end{lemma}

\begin{proof}
Consider a far edge $(r_i,s_i)$ satisfying $r_i\in J_{\mathrm R}$ and $s_i\in J_{\mathrm L}$.
The opposite case is analogous after exchanging left and right. By the triangle inequality,
\[
  c(P_i)\ge c(r_i,s_i)\ge(1-2\gamma)\Delta.
\]
If $(r_i,s_i)$ were short, the definition of $\gamma$ in \eqref{eq:length-level-parameter} would give
\[
  \frac{\phi_i}{\tau}\ge\frac{\tau-1}{4\tau}(1-2\gamma)\Delta
  >3\gamma\Delta.
\]
On the other hand, since $\widehat y_i(r_i)=\phi_i$, the definition of the open span gives
\[
  (r_i-\phi_i/\tau,\ r_i+\phi_i/\tau)
  \subseteq\mathrm{span}_i(r_i)\subseteq I_i\subseteq I(r_i),
\]
where the second inclusion follows from \eqref{eq:search-inclusions}.
Thus, $r_i+3\gamma\Delta\in I(r_i)$, but $r_i\in J_{\mathrm R}$ implies
\[
  r_i+3\gamma\Delta\ge(1+2\gamma)\Delta>(1+\gamma)\Delta.
\]
This contradicts \eqref{eq:same-length-level-window}.
\end{proof}

Next, let $c_{\mathrm{sh}}$ and $c_{\mathrm{lo}}$ denote the total costs of the short and long edges corresponding to $B(r)$, respectively.
We relate these costs using the changes in the cost of the auxiliary matching along augmenting paths.
For this bound, we use ideas similar to those of Raghvendra~\cite[Lemma~2]{Raghvendra2018} and
Megow--N\"olke~\cite[Lemma~11]{MegowNoelke2025}.

\begin{lemma}[Comparison of the costs of short and long edges]
  \label{lem:long-short-cost}
  We have
  \begin{equation}
    \label{eq:long-short-cost}
    c_{\mathrm{lo}}\le\frac{4\tau}{\tau-1}c_{\mathrm{sh}}+2(\tau+1)\OPT(R(r)).
  \end{equation}
\end{lemma}

\begin{proof}
List the nodes of $B(r)$ in arrival order as $r_{i_0},\ldots,r_{i_q}=r$.
By Lemma~\ref{lem:same-length-level-geometry} and Lemma~\ref{lem:level-monotonicity}(1),
these are all the nodes on the path from $r_{i_0}$ to $r$.
Hence, $r_{i_{p-1}}\in\operatorname{ch}(r_{i_p})$ for $p=1,\ldots,q$.
Let
\[
  \mathcal V:=\bigcup_{p=0}^q\bigl(\operatorname{ch}(r_{i_p})\setminus B(r)\bigr)
\]
be the set of children of nodes on this path that do not belong to $B(r)$.
The set $\mathcal V$ is an antichain, and the sets $R(u)$ ($u\in\mathcal V$) partition $R(r)\setminus B(r)$.

Let
\[
  \Delta_p:=c(M_{i_p}^{\mathrm{aux}})-c(M_{i_p-1}^{\mathrm{aux}})
\]
be the change in the cost of the auxiliary matching at time $i_p$.
Lemma~\ref{lem:forest-matching} and \eqref{eq:saved-matching-root} give
\[
  \Delta_p=c(N^{r_{i_p}})-\sum_{u\in\operatorname{ch}(r_{i_p})}c(N^u).
\]
Summing over $p=0,\ldots,q$ cancels the costs of the stored matchings corresponding to all nodes of $B(r)$ except $r$.
By Lemma~\ref{lem:saved-matching-cost}, \eqref{eq:saved-matching-antichain-cost}, and the monotonicity of the optimal cost,
\begin{align*}
  \sum_{p=0}^q\Delta_p
  &=c(N^r)-\sum_{u\in\mathcal V}c(N^u)\\
  &\ge\OPT(R(r))-\tau\OPT(R(r)\setminus B(r))\\
  &\ge-(\tau-1)\OPT(R(r)).
\end{align*}

The definition of $\tau$-net cost and \eqref{eq:rm-aux-update} also give
\[
  \phi_{i_p}-\frac{\tau-1}{2}c(P_{i_p})=\frac{\tau+1}{2}\Delta_p.
\]
Therefore, the bound on the cost changes above implies
\begin{equation}
  \label{eq:same-length-level-net-cost}
  \sum_{r_i\in B(r)}\left(\phi_i-\frac{\tau-1}{2}c(P_i)\right)
  \ge-\frac{\tau^2-1}{2}\OPT(R(r)).
\end{equation}

For a long edge $(r_i,s_i)$, we have $\phi_i<(\tau-1)c(P_i)/4$, so
\[
  \phi_i-\frac{\tau-1}{2}c(P_i)\le-\frac{\tau-1}{4}c(P_i).
\]
For a short edge $(r_i,s_i)$, we bound the left-hand side from above by $\phi_i$.
Substituting these bounds into \eqref{eq:same-length-level-net-cost} yields
\[
  \frac{\tau-1}{4}\sum_{\substack{r_i\in B(r)\\(r_i,s_i)\text{ is long}}}c(P_i)
  \le\sum_{\substack{r_i\in B(r)\\(r_i,s_i)\text{ is short}}}\phi_i
  +\frac{\tau^2-1}{2}\OPT(R(r)).
\]
Since $s_i$ is an unused server before processing the arrival at time $i$,
the augmenting path consisting only of the edge $(r_i,s_i)$ is also a candidate, so $\phi_i\le\tau c(r_i,s_i)$.
The triangle inequality also gives $c(r_i,s_i)\le c(P_i)$.
Thus,
\[
  \frac{\tau-1}{4}c_{\mathrm{lo}}\le\tau c_{\mathrm{sh}}+\frac{\tau^2-1}{2}\OPT(R(r)),
\]
which proves the claim.
\end{proof}

\subsection{Comparison with the Optimal Cost}
\label{subsec:local-comparison}

For the same node $r$ as in the previous subsection, let
\[
  S':=\{s_i:r_i\in B(r)\}
\]
be the set of servers assigned by the original edges corresponding to $B(r)$.
We bound $\OPT(B(r);S')$, which appears in Lemma~\ref{lem:geometric-cost},
in terms of the optimal cost $\OPT(R(r))$ for the entire subtree.
As in Raghvendra~\cite[Lemma~12]{Raghvendra2018},
we prove the following lemma using the symmetric difference of two matchings.

\begin{lemma}
  \label{lem:restricted-optimum}
  We have
  \begin{equation}
    \label{eq:restricted-optimum}
    \OPT(B(r);S')\le2\tau\OPT(R(r)).
  \end{equation}
\end{lemma}

\begin{proof}
Consider the same antichain as in the proof of Lemma~\ref{lem:long-short-cost},
\[
  \mathcal V:=\bigcup_{r_i\in B(r)}
    \bigl(\operatorname{ch}(r_i)\setminus B(r)\bigr).
\]
Since the sets $R(u)$ ($u\in\mathcal V$) partition $R(r)\setminus B(r)$,
\[
  N':=\bigcup_{u\in\mathcal V}N^u
\]
is a perfect matching between $R(r)\setminus B(r)$ and $S(r)\setminus S'$.
By \eqref{eq:saved-matching-antichain-cost}, the monotonicity of the optimal cost, and Lemma~\ref{lem:saved-matching-cost},
\[
  \begin{aligned}
    c(N')&\le\tau\OPT(R(r)\setminus B(r))\le\tau\OPT(R(r)),\\
    c(N^r)&\le\tau\OPT(R(r)).
  \end{aligned}
\]

Each path component of the symmetric difference $N^r\triangle N'$ has a request in $B(r)$ and a server in $S'$ as its endpoints.
Indeed, the vertices of degree $1$ are precisely those in $B(r)\cup S'$,
and the first and last edges of each path both belong to $N^r$.
Since the path components are vertex-disjoint, connecting their endpoints directly gives
a perfect matching between $B(r)$ and $S'$.
By the triangle inequality, the cost of this matching is at most $c(N^r)+c(N')$.
Therefore,
\[
  \OPT(B(r);S')\le c(N^r)+c(N')\le2\tau\OPT(R(r)).
\]
\end{proof}

We now combine these bounds to prove Lemma~\ref{lem:same-length-level-cost}.

\begin{proof}[Proof of Lemma~\ref{lem:same-length-level-cost}]
By Lemma~\ref{lem:same-length-level-geometry}, the configuration of $B(r),S'$ is $\gamma$-well-separated,
and the corresponding matching of original edges is $\gamma$-well-aligned.
Moreover, Lemma~\ref{lem:far-is-long} implies that every short edge is close or medium, and every far edge is long.
Hence, Lemma~\ref{lem:geometric-cost} and Lemma~\ref{lem:restricted-optimum} give
\begin{equation}
  \label{eq:short-cost-geometric}
  \begin{aligned}
    c_{\mathrm{sh}}
    &\le\left(\frac2\gamma+3\right)\OPT(B(r);S')
      +\frac{4\gamma}{1-2\gamma}c_{\mathrm{lo}}\\
    &\le2\tau\left(\frac2\gamma+3\right)\OPT(R(r))
      +\frac{4\gamma}{1-2\gamma}c_{\mathrm{lo}}.
  \end{aligned}
\end{equation}

Multiply both sides of \eqref{eq:short-cost-geometric} by $1-2\gamma$ and substitute Lemma~\ref{lem:long-short-cost}.
The definition of $\gamma$ in \eqref{eq:length-level-parameter} gives
\[
  1-2\gamma-\frac{16\tau\gamma}{\tau-1}=\frac12,
\]
and hence
\[
  c_{\mathrm{sh}}\le
  \left[4\tau\left(\frac2\gamma+3\right)(1-2\gamma)
    +16\gamma(\tau+1)\right]\OPT(R(r)).
\]
Applying Lemma~\ref{lem:long-short-cost} again yields
\begin{align*}
  \sum_{r_i\in B(r)}c(r_i,s_i)
  &=c_{\mathrm{sh}}+c_{\mathrm{lo}}\\
  &\le\frac{5\tau-1}{\tau-1}c_{\mathrm{sh}}
    +2(\tau+1)\OPT(R(r))\\
  &\le C_0\OPT(R(r)).
\end{align*}
For the last inequality, we used the identity
\[
  \frac{16\gamma(5\tau-1)}{\tau-1}+2=4(1+2\gamma),
\]
which follows from the definition of $\gamma$, together with the definition of $C_0$.
\end{proof}

\section{Recourse Analysis}
\label{sec:recourse-analysis}

In this section, we identify the requests whose assignments may change in each update,
and bound the number of times each update can affect a request.

\subsection{Requests Whose Assignments Change in Each Update}
\label{subsec:changed-requests}

Consider the updates at time $t=2,\ldots,n$.
After adding the original edge $(r_t,s_t)$, let
\begin{equation}
  \label{eq:recourse-intermediate-matchings}
  \begin{aligned}
    M_t^F&:=\mathcal C\!\left(\mathcal C(M_t^-,N_{t-1}),F_t\right),\\
    M_t^N&:=\mathcal C\!\left(\mathcal C(M_t^-,N_t),F_t\right)
  \end{aligned}
\end{equation}
be the intermediate matchings obtained by updating the set of fixed edges to $F_t$,
and then updating the specified matching to $N_t$, respectively.
The output $M_t$ is then obtained by rebuilding the base matching if necessary.

\begin{lemma}[Changes in assignment caused by each update]
  \label{lem:update-support}
  The following hold at each time $t=2,\ldots,n$.
  \begin{enumerate}
    \item
      The matchings $M_{t-1}\cup\{(r_t,s_t)\}$ and $M_t^F$ assign different servers
      to at most $2|F_t\setminus F_{t-1}|$ requests.
    \item
      We have
      \begin{equation}
        \label{eq:saved-matching-update-support}
        \{r\in R_t:M_t^F(r)\ne M_t^N(r)\}
        \subseteq
        \bigcup_{\substack{u\in\operatorname{ch}(r_t)\\b(u)<b(r_t)}}
          \bigl(R(u)\setminus\dom F_t\bigr).
      \end{equation}
    \item
      We have
      \begin{equation}
        \label{eq:rebuilding-output-support}
        \{r\in R_t:M_t^N(r)\ne M_t(r)\}
        \subseteq
        \{r\in R(r_t)\setminus\dom F_t:b(r)=b(r_t)\}.
      \end{equation}
  \end{enumerate}
\end{lemma}

\begin{proof}
We first prove (1). We have $M_t^-=M_{t-1}^{\mathrm{base}}\cup\{(r_t,s_t)\}$,
and neither $N_{t-1}$ nor $F_{t-1}$ contains an edge incident to $r_t$ or $s_t$.
Thus, adding the original edge $(r_t,s_t)$ does not affect the assignments of other requests in the two applications of $\mathcal C$. That is,
\[
  \mathcal C\!\left(\mathcal C(M_t^-,N_{t-1}),F_{t-1}\right)
  =M_{t-1}\cup\{(r_t,s_t)\}.
\]

Keeping $M:=\mathcal C(M_t^-,N_{t-1})$ unchanged, add edges one at a time to obtain $F_t$ from $F_{t-1}$.
Let $F$ be the set of fixed edges at some point in this process, let $X:=\mathcal C(M,F)$ be the corresponding matching,
and let $(r_i,s_i)\in F_t\setminus F$ be the next edge to add.
Since $F_t$ is a matching, neither $r_i$ nor $s_i$ is incident to an edge of $F$.
This addition corresponds to adding the directed edge $s_i\to r_i$ to $G(M,F)$.
If $X(r_i)=s_i$, the path from $r_i$ to $s_i$ becomes a cycle, and no assignment changes.
Otherwise, writing $r_j:=X^{-1}(s_i)$,
the path from $r_j$ to $s_i$ and the path from $r_i$ to $X(r_i)$ are joined, and the only changes are the two reassignments
\[
  r_i\mapsto s_i,\qquad r_j\mapsto X(r_i).
\]
Thus, even after all edges have been added, at most $2|F_t\setminus F_{t-1}|$ requests
have different assignments in the initial and final matchings.

We next prove (2). For $u\in\operatorname{ch}(r_t)$, Lemma~\ref{lem:level-monotonicity}(1) gives
$b(u)\le b(r_t)$. If $b(u)=b(r_t)$, the condition for selecting stored matchings within the subtree of $u$ remains unchanged.
If $b(u)<b(r_t)$, the node $u$ itself is selected. Hence,
\[
  N_t\big|_{R(u)}=
  \begin{cases}
    N_{t-1}\big|_{R(u)} & \bigl(b(u)=b(r_t)\bigr),\\
    N^u & \bigl(b(u)<b(r_t)\bigr)
  \end{cases}.
\]
The selection also remains unchanged for roots at time $t-1$ that do not belong to $\operatorname{ch}(r_t)$,
and $r_t\notin\dom N_t$.

For each root $u$ at time $t-1$, Lemma~\ref{lem:base-matching-servers} gives
$M_t^-(R(u))=S(u)$, and we have $M_t^-(r_t)=s_t$.
Every edge of $N_{t-1}$ and $N_t$ lies between $R(u)$ and $S(u)$ for some such root $u$.
Furthermore, since $F_t\subseteq M_t^{\mathrm{on}}$, every edge of $F_t$ also lies between $R(u)$ and $S(u)$ for some such root,
or between the new pair $\{r_t\},\{s_t\}$.
Applying Lemma~\ref{lem:combination-restriction} to the inner operation shows that
both $\mathcal C(M_t^-,N_{t-1})$ and $\mathcal C(M_t^-,N_t)$ assign $R(u)$ to $S(u)$ for each root $u$ at time $t-1$.
Thus, we can also apply Lemma~\ref{lem:combination-restriction} to the outer operation and obtain
\[
  \begin{aligned}
    M_t^F\big|_{R(u)}
    &=\mathcal C\!\left(\mathcal C\!\left(M_t^-\big|_{R(u)},N_{t-1}\big|_{R(u)}\right),F_t\big|_{R(u)}\right),\\
    M_t^N\big|_{R(u)}
    &=\mathcal C\!\left(\mathcal C\!\left(M_t^-\big|_{R(u)},N_t\big|_{R(u)}\right),F_t\big|_{R(u)}\right).
  \end{aligned}
\]
Therefore, for every root $u$ satisfying
\[
  N_{t-1}\big|_{R(u)}=N_t\big|_{R(u)},
\]
the assignments on $R(u)$ in $M_t^F$ and $M_t^N$ coincide.
Both matchings also assign $r_t$ to $s_t$.
It follows that $M_t^F$ and $M_t^N$ can differ only on $R(u)$ for children $u$ satisfying $b(u)<b(r_t)$.
Among these requests, both matchings use the same edge of $F_t$ for every request in $\dom F_t$, proving (2).

We finally prove (3). If no rebuilding occurs, then $M_t^N=M_t$, and the claim is immediate.
By Lemma~\ref{lem:base-matching-servers} and the definition of rebuilding,
both $M_t^-$ and $M_t^{\mathrm{base}}$ assign $R(u)$ to $S(u)$ for each root $u$ at time $t$.
Each edge of $N_t$ or $F_t$ also lies between $R(u)$ and $S(u)$ for some root $u$.
Since rebuilding changes the base matching only on $R(r_t)$,
Lemma~\ref{lem:combination-restriction} implies that the assignments in $M_t^N$ and $M_t$ coincide outside $R(r_t)$.

Next, consider any $u\in\mathcal V_t$.
Lemma~\ref{lem:combination-feasibility} gives
\[
  \mathcal C(M_t^-,N_t)\big|_{R(u)}
  =N^u
  =\mathcal C(M_t^{\mathrm{base}},N_t)\big|_{R(u)}.
\]
Thus, the image of $R(u)$ is the whole set $S(u)$ under either matching.
Moreover, since $S(u)=M_t^{\mathrm{on}}(R(u))$ and $F_t\subseteq M_t^{\mathrm{on}}$,
each edge of $F_t$ joins $R(u)$ to $S(u)$ or $R_t\setminus R(u)$ to $S_t\setminus S(u)$.
Applying Lemma~\ref{lem:combination-restriction} to the outer operation yields
\[
  M_t^N\big|_{R(u)}
  =\mathcal C\!\left(N^u,F_t\big|_{R(u)}\right)
  =M_t\big|_{R(u)}.
\]
Hence, the assignments of requests in $\dom N_t$ do not change.
Furthermore, requests in $\dom F_t$ use their edges of $F_t$ both before and after rebuilding.
Therefore, the requests whose assignments change belong to
\[
  R(r_t)\setminus\bigl(\dom N_t\cup\dom F_t\bigr).
\]
Applying Lemma~\ref{lem:selected-saved-matchings} proves (3).
\end{proof}

Every previously arrived request whose assignment differs between the initial matching $M_{t-1}\cup\{(r_t,s_t)\}$ and the final matching $M_t$
changes its assignment at least once along the sequence of intermediate matchings above.
Thus, summing the numbers of changes in the individual updates gives an upper bound on $\rec_t$.

\subsection{Bounding the Number of Rebuildings}
\label{subsec:rebuilding-count}

By Lemma~\ref{lem:update-support}(3), rebuilding can change the assignment of a request
only when a node on the path from that request to the root is created.
In this subsection, we bound the number of rebuildings performed when creating nodes on this path whose total level equals a fixed integer.

\begin{lemma}[Number of rebuildings at a single total level]
  \label{lem:rebuilding-count}
  Define the constant $C_1$, which depends only on $\tau,\beta$, by
  \begin{equation}
    \label{eq:rebuilding-count-constant}
    C_1:=1+\left\lceil\frac{2(\beta+C_0)}{\beta-\tau}\right\rceil.
  \end{equation}
  For any time $t$, request $r\in R_t$, and integer $k$,
  consider the nodes of total level $k$ on the path from $r$ to the root in $\mathcal T_t$.
  At most $C_1$ rebuildings are performed when these nodes are created.
\end{lemma}

\begin{proof}
Fix a time $t$, a request $r\in R_t$, and an integer $k$.
List the corresponding nodes in arrival order as
\[
  r_{i_0},r_{i_1},\ldots,r_{i_q}
  \qquad(i_0<i_1<\cdots<i_q).
\]
By Lemma~\ref{lem:level-monotonicity}(1), $r_{i_{j-1}}$ is a child of $r_{i_j}$ for each $j=1,\ldots,q$.
Moreover, by part (2) of the same lemma, these nodes have equal length levels and equal cost levels.
Thus, setting
\[
  W:=2^{\ell_{\mathrm{cost}}(r_{i_0})},
\]
we have
\[
  W\le\OPT(R(r_{i_j}))<2W
  \qquad(j=0,\ldots,q).
\]

We count the possible rebuilding when the first node $r_{i_0}$ is created separately as at most one,
and bound the number of subsequent rebuildings.
If $q=0$, this proves the claim, so assume $q\ge1$ below.
Write
\[
  c_j:=c\!\left(M_{i_j}^{\mathrm{base}}\big|_{R(r_{i_j})}\right)
  \qquad(j=0,\ldots,q)
\]
for the cost of the base matching on $R(r_{i_j})$ after the update at time $i_j$.
For $j=1,\ldots,q$, let
\[
  a_j:=
  \sum_{\substack{u\in\operatorname{ch}(r_{i_j})\\u\ne r_{i_{j-1}}}}
  c\!\left(M_{i_j-1}^{\mathrm{base}}\big|_{R(u)}\right)
\]
be the cost contributed by children other than $r_{i_{j-1}}$, and let
\[
  \Delta_j:=c\!\left(M_{i_j}^-\big|_{R(r_{i_j})}\right)-c_j
\]
be the decrease in cost due to rebuilding at time $i_j$.
If no rebuilding occurs, then $\Delta_j=0$.

The node $r_{i_{j-1}}$ remains a root from the end of the update at time $i_{j-1}$ until immediately before the arrival of $r_{i_j}$.
By the update rule in Section~\ref{subsec:rebuilding}, the base matching on $R(r_{i_{j-1}})$ does not change during this interval.
Since $R(r_{i_j})$ is partitioned into $R(r_{i_{j-1}})$, the sets $R(u)$ appearing in the sum defining $a_j$, and $\{r_{i_j}\}$, we obtain
\begin{equation}
  \label{eq:rebuilding-cost-balance}
  c_j=c_{j-1}+a_j+c(r_{i_j},s_{i_j})-\Delta_j
  \qquad(j=1,\ldots,q).
\end{equation}

The node set
\[
  \{r_{i_0}\}\cup
  \bigcup_{j=1}^{q}
  \left(\operatorname{ch}(r_{i_j})\setminus\{r_{i_{j-1}}\}\right)
\]
is an antichain.
By Lemma~\ref{lem:forest-structure}(2), the corresponding request sets are pairwise disjoint
and all are contained in $R(r_{i_q})$.
Hence, Lemma~\ref{lem:base-matching-cost}(1), \eqref{eq:opt-disjoint}, and the monotonicity of the optimal cost imply
\begin{align*}
  c_0+\sum_{j=1}^{q}a_j
  &\le\beta\left(
    \OPT(R(r_{i_0}))
    +\sum_{j=1}^{q}
      \sum_{\substack{u\in\operatorname{ch}(r_{i_j})\\u\ne r_{i_{j-1}}}}
      \OPT(R(u))\right)\\
  &\le\beta\OPT(R(r_{i_q})).
\end{align*}
On the other hand, $r_{i_1},\ldots,r_{i_q}$ have the same length level as $r_{i_q}$,
so they belong to $B(r_{i_q})$.
Lemma~\ref{lem:same-length-level-cost} gives
\[
  \sum_{j=1}^{q}c(r_{i_j},s_{i_j})
  \le\sum_{r_i\in B(r_{i_q})}c(r_i,s_i)
  \le C_0\OPT(R(r_{i_q})).
\]

Summing \eqref{eq:rebuilding-cost-balance} over $j=1,\ldots,q$
and using $c_q\ge0$ together with the two cost bounds above, we obtain
\begin{align*}
  \sum_{j=1}^{q}\Delta_j
  &=c_0+\sum_{j=1}^{q}a_j
    +\sum_{j=1}^{q}c(r_{i_j},s_{i_j})-c_q\\
  &\le(\beta+C_0)\OPT(R(r_{i_q}))\\
  &<2(\beta+C_0)W.
\end{align*}
At each time $i_j$ when rebuilding occurs, however, Lemma~\ref{lem:base-matching-cost}(2) gives
\[
  \Delta_j>(\beta-\tau)\OPT(R(r_{i_j}))
  \ge(\beta-\tau)W.
\]
Therefore, the number of rebuildings performed when $r_{i_1},\ldots,r_{i_q}$ are created
is less than $2(\beta+C_0)/(\beta-\tau)$.
Adding at most one rebuilding for the first node $r_{i_0}$ gives the claimed bound $C_1$.
\end{proof}

\subsection{Level Changes Before an Edge Is Fixed}
\label{subsec:level-range}

To bound the number of changes due to reselecting stored assignments,
we bound the difference in total level between a request that is not yet fixed and the root of the tree containing that request.
As preparation, we bound the lengths of intervals and the cost of the original edge of each request.

\begin{lemma}
  \label{lem:interval-length-bound}
  For every time $t=1,\ldots,n$ and every node $u\in R_t$,
  \begin{equation}
    \label{eq:interval-length-bound}
    |I(u)|\le2\tau t^2\OPT_t.
  \end{equation}
\end{lemma}

\begin{proof}
By \eqref{eq:rm-dual-search-update}, the dual variable of each request increases by at most $\phi_j$ during the search at time $j$.
The dual variable of a request starts at $0$ and decreases under the correction in \eqref{eq:rm-dual-correction}, so
\[
  Y_t(r)\le\sum_{j=1}^{t}\phi_j
  \qquad(r\in R_t).
\]
Moreover, since $P_j\setminus M_{j-1}^{\mathrm{aux}}\subseteq M_j^{\mathrm{aux}}$,
the definition of $\tau$-net cost and \eqref{eq:rm-aux-cost} imply
\[
  \phi_j
  \le\tau c\!\left(P_j\setminus M_{j-1}^{\mathrm{aux}}\right)
  \le\tau c(M_j^{\mathrm{aux}})
  \le\tau^2\OPT_j.
\]
Thus, the monotonicity of the optimal cost gives
\[
  Y_t(r)\le\tau^2t\OPT_t
  \qquad(r\in R_t).
\]

Since $Y_j(r)$ is nondecreasing in $j$, the definition of search intervals gives, for each $j=1,\ldots,t$,
\[
  I_j\subseteq\bigcup_{r\in B_j}\overline{\mathrm{span}}_j(r)
  \subseteq\bigcup_{r\in R_t}\overline{\mathrm{span}}_t(r).
\]
By the construction of intervals in \eqref{eq:node-interval}, for every $u\in R_t$,
\[
  I(u)=\bigcup_{r_j\in R(u)}I_j
  \subseteq\bigcup_{r\in R_t}\overline{\mathrm{span}}_t(r).
\]
The length of $\overline{\mathrm{span}}_t(r)$ is $2Y_t(r)/\tau$, so
\[
  |I(u)|\le\sum_{r\in R_t}\frac{2Y_t(r)}{\tau}
  \le2\tau t^2\OPT_t.
\]
\end{proof}

\begin{lemma}
  \label{lem:arrival-length-cost}
  For each $i=1,\ldots,n$,
  \begin{equation}
    \label{eq:arrival-length-cost}
    c(r_i,s_i)\le |I(r_i)|,
    \qquad
    c(r_i,s_i)\le2\tau\OPT(R(r_i)).
  \end{equation}
\end{lemma}

\begin{proof}
By Lemma~\ref{lem:forest-structure}(3), we have $r_i\in I(r_i)$ and $s_i\in\overline{I(r_i)}$,
which gives the first inequality.

By Lemma~\ref{lem:forest-matching}, the assignments in the auxiliary matching do not change outside $R(r_i)$.
By \eqref{eq:saved-matching-root} and the definition of $N^{r_i}$, the edge sets on $R(r_i)$ before and after the update
are $\bigcup_{v\in\operatorname{ch}(r_i)}N^v$ and $N^{r_i}$, respectively.
The update rule \eqref{eq:rm-aux-update} therefore gives
\[
  P_i=\left(\bigcup_{v\in\operatorname{ch}(r_i)}N^v\right)
      \mathbin{\triangle}N^{r_i}.
\]
Since $\operatorname{ch}(r_i)$ is an antichain, the triangle inequality,
Lemma~\ref{lem:saved-matching-cost}, \eqref{eq:saved-matching-antichain-cost}, and the monotonicity of the optimal cost yield
\begin{align*}
  c(r_i,s_i)
  &\le c(P_i)\\
  &\le c(N^{r_i})+\sum_{v\in\operatorname{ch}(r_i)}c(N^v)\\
  &\le\tau\OPT(R(r_i))
       +\tau\OPT(R(r_i)\setminus\{r_i\})\\
  &\le2\tau\OPT(R(r_i)),
\end{align*}
which proves the second inequality.
\end{proof}

We use these bounds to control the change in total level before an original edge is fixed.

\begin{lemma}[Change in total level before a request is fixed]
  \label{lem:unfixed-level-range}
  Define the quantity $L_n$, which depends on $\tau,\delta$ and $n$, by
  \begin{equation}
    \label{eq:level-range-constant}
    L_n:=2+\log_{1+\gamma}\frac{2\tau n^3}{\delta}
          +\log_2\frac{2\tau n}{\delta}.
  \end{equation}
  Consider a request $r_i\in R_t\setminus\dom F_t$ that is not yet fixed at time $t$,
  and let $u$ be the root of the tree containing $r_i$ in $\mathcal T_t$.
  Then neither $\rho(r_i)$ nor $\rho(u)$ is $-\infty$, and
  \begin{equation}
    \label{eq:unfixed-level-range}
    0\le\rho(u)-\rho(r_i)\le L_n.
  \end{equation}
\end{lemma}

\begin{proof}
By the definition of $F_t$,
\[
  c(r_i,s_i)>\frac{\delta\OPT_t}{n}\ge0,
  \qquad
  \frac{\OPT_t}{c(r_i,s_i)}<\frac n\delta.
\]
Lemma~\ref{lem:arrival-length-cost} gives $|I(r_i)|>0$ and $\OPT(R(r_i))>0$.
Hence, by Lemma~\ref{lem:level-monotonicity}(1), neither $\rho(r_i)$ nor $\rho(u)$ is $-\infty$,
and $\rho(r_i)\le\rho(u)$.

Using Lemma~\ref{lem:interval-length-bound} and Lemma~\ref{lem:arrival-length-cost}, together with $t\le n$, we obtain
\[
  \frac{|I(u)|}{|I(r_i)|}
  \le\frac{2\tau t^2\OPT_t}{c(r_i,s_i)}
  <\frac{2\tau n^3}{\delta}.
\]
Moreover, since $R(u)\subseteq R_t$, the monotonicity of the optimal cost and Lemma~\ref{lem:arrival-length-cost} give
\[
  \frac{\OPT(R(u))}{\OPT(R(r_i))}
  \le\frac{2\tau\OPT_t}{c(r_i,s_i)}
  <\frac{2\tau n}{\delta}.
\]
By the definitions of the levels and the inequality $\lfloor x\rfloor-\lfloor y\rfloor\le x-y+1$,
\begin{align*}
  \rho(u)-\rho(r_i)
  &=\ell_{\mathrm{len}}(u)-\ell_{\mathrm{len}}(r_i)
    +\ell_{\mathrm{cost}}(u)-\ell_{\mathrm{cost}}(r_i)\\
  &\le2+\log_{1+\gamma}\frac{|I(u)|}{|I(r_i)|}
        +\log_2\frac{\OPT(R(u))}{\OPT(R(r_i))}\\
  &\le L_n,
\end{align*}
which proves the claim.
\end{proof}

\subsection{Cumulative Recourse and Parameter Selection}
\label{subsec:total-recourse}

We bound the cumulative recourse by summing the numbers of changes caused by the three types of updates in Lemma~\ref{lem:update-support}.

\begin{proposition}[Cumulative recourse]
  \label{prop:total-recourse}
  The algorithm in Section~\ref{sec:algorithm} satisfies, at each time $t=1,\ldots,n$,
  \begin{equation}
    \label{eq:total-recourse-bound}
    \Rec(t)\le t\left(C_1h+\frac{L_n}{h}+3\right).
  \end{equation}
\end{proposition}

\begin{proof}
Since $\rec_1=0$, consider the three types of updates at times $j=2,\ldots,t$
and sum the numbers of requests whose assignments change in each update.
By the argument in Section~\ref{subsec:changed-requests}, this sum is an upper bound on $\Rec(t)$.

\paragraph{Updating $F_t$.}
By Lemma~\ref{lem:update-support}(1) and the monotonicity of $F_j$, the total number of changes due to updates of $F_j$ is at most
\[
  2\sum_{j=2}^{t}|F_j\setminus F_{j-1}|
  =2|F_t\setminus F_1|
  \le2t.
\]

\paragraph{Updating $N_t$.}
Fix a request $r_i$ whose assignment changes due to an update of $N_j$ by time $t$,
and let $t'$ be the last time at which such a change occurs.
By Lemma~\ref{lem:update-support}(2), each time an update of $N_j$ changes the assignment of $r_i$,
the block index of the root of the tree containing $r_i$ strictly increases.
Moreover, by Lemma~\ref{lem:level-monotonicity}(1), the block index of this root is nondecreasing over time.
The roots at times $i$ and $t'$ are $r_i$ and $r_{t'}$, respectively.
Furthermore, Lemma~\ref{lem:update-support}(2) gives $r_i\notin\dom F_{t'}$, so
Lemma~\ref{lem:unfixed-level-range} implies that neither $\rho(r_i)$ nor $\rho(r_{t'})$ is $-\infty$,
and $\rho(r_{t'})-\rho(r_i)\le L_n$.
Thus,
\[
  \text{number of reassignments of $r_i$ due to updates of $N_j$}
  \le b(r_{t'})-b(r_i).
\]
Also,
\begin{align*}
  b(r_{t'})-b(r_i)
  &=\left\lfloor\frac{\rho(r_{t'})}{h}\right\rfloor
    -\left\lfloor\frac{\rho(r_i)}{h}\right\rfloor\\
  &\le1+\frac{\rho(r_{t'})-\rho(r_i)}{h}\\
  &\le1+\frac{L_n}{h}.
\end{align*}
Since $t$ requests have arrived, the total number of changes due to updates of $N_j$
is at most $t(1+L_n/h)$.

\paragraph{Rebuilding the base matching.}
Fix a request $r_i$ whose assignment changes due to rebuilding.
By Lemma~\ref{lem:update-support}(3), if rebuilding at time $j$ changes the assignment of $r_i$, then
\[
  r_i\in R(r_j)\setminus\dom F_j,
  \qquad b(r_i)=b(r_j).
\]
That is, rebuilding can change the assignment of $r_i$ only when $r_i$ is not fixed
and the block index of the root of the tree containing $r_i$ equals $b(r_i)$.

By Lemma~\ref{lem:unfixed-level-range}, $\rho(r_i)$ is not $-\infty$,
so the block corresponding to $b(r_i)$ contains $h$ integer values of the total level.
Moreover, since $r_i\in R(r_j)$, the node $r_j$ lies on the path from $r_i$ to the root in $\mathcal T_t$.
By Lemma~\ref{lem:rebuilding-count}, at most $C_1$ rebuildings occur when nodes of each total level on this path are created.
Thus, the number of changes due to rebuilding is at most $C_1h$ for each request,
and at most $tC_1h$ in total over all requests.

Adding the bounds above, we obtain
\[
  \Rec(t)
  \le2t+t\left(1+\frac{L_n}{h}\right)+tC_1h
  =t\left(C_1h+\frac{L_n}{h}+3\right).
\]
\end{proof}

We combine the bounds obtained so far to prove Theorem~\ref{thm:main}.

\begin{proof}[Proof of Theorem~\ref{thm:main}]
Choose the parameters of the algorithm in Section~\ref{sec:algorithm} as
\begin{equation}
  \label{eq:parameter-selection}
  \begin{gathered}
    \tau:=1+\frac{\varepsilon}{6},\qquad
    \beta:=1+\frac{\varepsilon}{3},\qquad
    \delta:=\frac{\varepsilon}{6},\\
    h:=\left\lceil\sqrt{\log_2 n}\right\rceil.
  \end{gathered}
\end{equation}
Since $\beta+2\tau+2\delta=3+\varepsilon$, the claimed competitive ratio follows from Lemma~\ref{lem:output-cost}.

Moreover, since
\[
  \gamma=\frac{\varepsilon}{192+36\varepsilon}=\Theta(\varepsilon),
  \qquad
  \beta-\tau=\frac{\varepsilon}{6},
\]
the definitions of the constants in Lemma~\ref{lem:same-length-level-cost} and Lemma~\ref{lem:rebuilding-count} give
\[
  C_0=\Theta(\varepsilon^{-2}),
  \qquad
  C_1=\Theta(\varepsilon^{-3}).
\]
Furthermore, since $\log_2(1+\gamma)=\Theta(\varepsilon)$,
the quantity $L_n$ in Lemma~\ref{lem:unfixed-level-range} satisfies
\begin{align*}
  L_n
  &=O\!\left(\varepsilon^{-1}
    \left(\log_2 n+\log_2\frac1\varepsilon\right)\right)\\
  &=O\!\left(\varepsilon^{-2}\log_2 n\right).
\end{align*}
The last bound uses $\log_2(1/\varepsilon)=O(\varepsilon^{-1})$ and $\log_2 n\ge1$.

By the choice of $h$,
\[
  \sqrt{\log_2 n}\le h\le2\sqrt{\log_2 n}.
\]
Substituting into Proposition~\ref{prop:total-recourse} yields
\[
  \Rec(t)
  \le t\left(C_1h+\frac{L_n}{h}+3\right)
  =O\!\left(\varepsilon^{-3}t\sqrt{\log_2 n}\right).
\]
\end{proof}

\section*{Use of AI}
ChatGPT was used in the design of the algorithm, the derivation of the proofs, and the preparation of the manuscript.
In particular, major parts of the proofs presented in this paper are based on the results of explorations by ChatGPT.
The author verified the resulting proofs and made the necessary corrections.
The author is responsible for the contents of this paper.


\begin{thebibliography}{BGJPPR26}
\bibitem[Rag16]{Raghvendra2016}
Sharath Raghvendra.
\newblock A Robust and Optimal Online Algorithm for Minimum Metric Bipartite Matching.
\newblock In \emph{Approximation, Randomization, and Combinatorial Optimization.
Algorithms and Techniques (APPROX/RANDOM 2016)},
LIPIcs, volume 60, pages 18:1--18:16, 2016.
\newblock \url{https://doi.org/10.4230/LIPIcs.APPROX-RANDOM.2016.18}.

\bibitem[Rag18]{Raghvendra2018}
Sharath Raghvendra.
\newblock Optimal Analysis of an Online Algorithm for the Bipartite Matching Problem on a Line.
\newblock In \emph{34th International Symposium on Computational Geometry (SoCG 2018)},
LIPIcs, volume 99, pages 67:1--67:14, 2018.
\newblock \url{https://doi.org/10.4230/LIPIcs.SoCG.2018.67}.

\bibitem[MN25]{MegowNoelke2025}
Nicole Megow and Lukas N\"olke.
\newblock Online Metric Matching on the Line with Recourse.
\newblock \emph{Algorithmica}, volume 87, pages 813--841, 2025.
\newblock \url{https://doi.org/10.1007/s00453-025-01299-8}.

\bibitem[KP93]{KalyanasundaramPruhs1993}
Bala Kalyanasundaram and Kirk Pruhs.
\newblock Online Weighted Matching.
\newblock \emph{Journal of Algorithms}, 14(3):478--488, 1993.
\newblock \url{https://doi.org/10.1006/jagm.1993.1026}.

\bibitem[KMV94]{KhullerMitchellVazirani1994}
Samir Khuller, Stephen G. Mitchell, and Vijay V. Vazirani.
\newblock On-line Algorithms for Weighted Bipartite Matching and Stable Marriages.
\newblock \emph{Theoretical Computer Science}, 127(2):255--267, 1994.
\newblock \url{https://doi.org/10.1016/0304-3975(94)90042-6}.

\bibitem[MNP06]{MeyersonNanavatiPoplawski2006}
Adam Meyerson, Akash Nanavati, and Laura Poplawski.
\newblock Randomized Online Algorithms for Minimum Metric Bipartite Matching.
\newblock In \emph{Proceedings of the 17th Annual ACM--SIAM Symposium on
Discrete Algorithms (SODA)}, pages 954--959, 2006.
\newblock \url{https://doi.org/10.1145/1109557.1109662}.

\bibitem[BBGN14]{BansalBuchbinderGuptaNaor2014}
Nikhil Bansal, Niv Buchbinder, Anupam Gupta, and Joseph (Seffi) Naor.
\newblock A Randomized $O(\log^2 k)$-Competitive Algorithm for Metric Bipartite Matching.
\newblock \emph{Algorithmica}, 68:390--403, 2014.
\newblock \url{https://doi.org/10.1007/s00453-012-9676-9}.

\bibitem[GL12]{GuptaLewi2012}
Anupam Gupta and Kevin Lewi.
\newblock The Online Metric Matching Problem for Doubling Metrics.
\newblock In \emph{Automata, Languages, and Programming (ICALP)},
volume 7391 of \emph{Lecture Notes in Computer Science},
pages 424--435, 2012.
\newblock \url{https://doi.org/10.1007/978-3-642-31594-7_36}.

\bibitem[ABNPS19]{AntoniadisEtAl2019}
Antonios Antoniadis, Neal Barcelo, Michael Nugent, Kirk Pruhs,
and Michele Scquizzato.
\newblock A $o(n)$-Competitive Deterministic Algorithm for Online Matching on a Line.
\newblock \emph{Algorithmica}, 81(7):2917--2933, 2019.
\newblock \url{https://doi.org/10.1007/s00453-019-00565-w}.

\bibitem[NR17]{NayyarRaghvendra2017}
Krati Nayyar and Sharath Raghvendra.
\newblock An Input Sensitive Online Algorithm for the Metric Bipartite Matching Problem.
\newblock In \emph{Proceedings of the 58th IEEE Annual Symposium on
Foundations of Computer Science (FOCS)}, pages 505--515, 2017.
\newblock \url{https://doi.org/10.1109/FOCS.2017.53}.

\bibitem[AFT18]{AntoniadisFischerToennis2018}
Antonios Antoniadis, Carsten Fischer, and Andreas T{\"o}nnis.
\newblock A Collection of Lower Bounds for Online Matching on the Line.
\newblock In \emph{LATIN 2018: Theoretical Informatics},
volume 10807 of \emph{Lecture Notes in Computer Science},
pages 52--65, 2018.
\newblock \url{https://doi.org/10.1007/978-3-319-77404-6_5}.

\bibitem[PS21]{PesericoScquizzato2021}
Enoch Peserico and Michele Scquizzato.
\newblock Matching on the Line Admits No $o(\sqrt{\log n})$-Competitive Algorithm.
\newblock In \emph{48th International Colloquium on Automata, Languages,
and Programming (ICALP)}, LIPIcs, volume 198,
pages 103:1--103:3, 2021.
\newblock \url{https://doi.org/10.4230/LIPIcs.ICALP.2021.103}.

\bibitem[GGPW19]{GuptaEtAl2019}
Anupam Gupta, Guru Guruganesh, Binghui Peng, and David Wajc.
\newblock Stochastic Online Metric Matching.
\newblock In \emph{46th International Colloquium on Automata, Languages,
and Programming (ICALP 2019)}, LIPIcs, volume 132,
pages 67:1--67:14, 2019.
\newblock \url{https://doi.org/10.4230/LIPIcs.ICALP.2019.67}.

\bibitem[Har26]{Harada2026}
Tsubasa Harada.
\newblock Online Metric Matching with Unknown i.i.d. Arrivals.
\newblock arXiv:2611.04275, 2026.
\newblock \url{https://arxiv.org/abs/2611.04275}.

\bibitem[FMV26]{FakcharoenpholEtAl2026}
Jittat Fakcharoenphol, Pasin Manurangsi, and Phanu Vajanopath.
\newblock $O(1)$-Competitive Stochastic Online Metric Matching in General Metrics.
\newblock arXiv:2611.39159, 2026.
\newblock \url{https://arxiv.org/abs/2611.39159}.

\bibitem[FK26]{FanKang2026}
Chenglin Fan and Mingyu Kang.
\newblock Constant Competitive Ratios for Stochastic Online Metric Matching.
\newblock arXiv:2611.40856, 2026.
\newblock \url{https://arxiv.org/abs/2611.40856}.

\bibitem[BGJPPR26]{BansalEtAl2026}
Nikhil Bansal, Sreenivas Gollapudi, Peyman Jabbarzade,
Debmalya Panigrahi, Manish Purohit, and Mohammad Roghani.
\newblock A Constant-Competitive Algorithm for Stochastic Online Metric Matching.
\newblock arXiv:2612.12210, 2026.
\newblock \url{https://arxiv.org/abs/2612.12210}.

\bibitem[GKS20]{GuptaKrishnaswamySandeep2020}
Varun Gupta, Ravishankar Krishnaswamy, and Sai Sandeep.
\newblock Permutation Strikes Back: The Power of Recourse in Online Metric Matching.
\newblock In \emph{Approximation, Randomization, and Combinatorial Optimization.
Algorithms and Techniques (APPROX/RANDOM 2020)},
LIPIcs, volume 176, pages 40:1--40:20, 2020.
\newblock \url{https://doi.org/10.4230/LIPIcs.APPROX/RANDOM.2020.40}.

\bibitem[DRS26]{DasRaghvendraSeth2026}
Syamantak Das, Sharath Raghvendra, and Ritesh Seth.
\newblock Near Optimal Online Bipartite Matching on the Line with Amortized Logarithmic Recourse.
\newblock In \emph{46th IARCS Annual Conference on Foundations of Software
Technology and Theoretical Computer Science (FSTTCS 2026)},
LIPIcs, volume 400, pages 24:1--24:22, 2026.
\newblock \url{https://doi.org/10.4230/LIPIcs.FSTTCS.2026.24}.

\bibitem[BHR19]{BernsteinHolmRotenberg2019}
Aaron Bernstein, Jacob Holm, and Eva Rotenberg.
\newblock Online Bipartite Matching with Amortized $O(\log^2 n)$ Replacements.
\newblock \emph{Journal of the ACM}, 66(5):37:1--37:23, 2019.
\newblock \url{https://doi.org/10.1145/3344999}.

\bibitem[GGK16]{GuGuptaKumar2016}
Albert Gu, Anupam Gupta, and Amit Kumar.
\newblock The Power of Deferral: Maintaining a Constant-Competitive Steiner Tree Online.
\newblock \emph{SIAM Journal on Computing}, 45(1):1--28, 2016.
\newblock \url{https://doi.org/10.1137/140955276}.

\bibitem[ACEPS20]{AntoniadisEtAl2020}
Antonios Antoniadis, Christian Coester, Marek Eli\'{a}\v{s}, Adam Polak, and Bertrand Simon.
\newblock Online Metric Algorithms with Untrusted Predictions.
\newblock In \emph{Proceedings of the 37th International Conference on Machine Learning (ICML)},
volume 119 of \emph{Proceedings of Machine Learning Research}, pages 345--355, 2020.
\newblock \url{https://proceedings.mlr.press/v119/antoniadis20a.html}.

\bibitem[YY26]{YangYu2026}
Mingwei Yang and Sophie H. Yu.
\newblock Online Metric Matching: Beyond the Worst Case.
\newblock \emph{Operations Research}, 74(1):130--140, 2026.
\newblock \url{https://doi.org/10.1287/opre.2025.1646}.

\bibitem[HI26]{HaradaItoh2026}
Tsubasa Harada and Toshiya Itoh.
\newblock Near-Optimal Deterministic Online Transportation.
\newblock \emph{ACM Transactions on Algorithms}, 2026.
\newblock \url{https://doi.org/10.1145/3859481}.

\bibitem[AMPU26]{ArndtEtAl2026}
Stephen Arndt, Benjamin Moseley, Kirk Pruhs, and Marc Uetz.
\newblock Competitive Online Transportation Simplified.
\newblock In \emph{2026 SIAM Symposium on Simplicity in Algorithms (SOSA)},
pages 463--471, 2026.
\newblock \url{https://doi.org/10.1137/1.9781611978964.38}.

\bibitem[SDR26]{SethEtAl2026}
Ritesh Seth, Syamantak Das, and Sharath Raghvendra.
\newblock A Robustified Greedy Algorithm for Online Transportation
with Improved Competitive Guarantees.
\newblock arXiv:2609.39052, 2026.
\newblock \url{https://arxiv.org/abs/2609.39052}.

\bibitem[Jea26]{Jeang2026}
John Jeang.
\newblock Online Transportation via Shifted Geometric Scales.
\newblock arXiv:2611.17090, 2026.
\newblock \url{https://arxiv.org/abs/2611.17090}.
\end{thebibliography}
\end{document}